\documentclass[10pt,twocolumn,letterpaper]{article}
\usepackage{amsmath,amssymb,graphicx,xcolor}
\usepackage[numbers,sort&compress]{natbib}
\usepackage{hyperref}
\hypersetup{pdftitle={Massive scalar quasinormal modes and exceptional points of rotating black holes in dark matter halos},pdfauthor={Tieguang Zi}}
\definecolor{CitationBlue}{HTML}{164FB3}
\definecolor{CrossRefTeal}{HTML}{006B70}
\definecolor{JournalLink}{HTML}{364663}
\hypersetup{colorlinks=true,citecolor=CitationBlue,linkcolor=CrossRefTeal,
            urlcolor=JournalLink,breaklinks=true}

\newcommand{\M}{M_{\rm BH}}
\newcommand{\C}{\mathcal C}
\newcommand{\K}{{\rm K}}
\newcommand{\ep}{{\rm EP}}
\newcommand{\vac}{{\rm vac}}
\newcommand{\Iep}{\mathcal I_{\ep}}
\newcommand{\dI}{\Delta\mathcal I}

\begin{document}
\twocolumn[{%
\begin{minipage}{\textwidth}
\centering
{\Large\bfseries Massive scalar quasinormal modes and exceptional points\\
of rotating black holes in dark matter halos\par}
\medskip
{\large \href{https://orcid.org/0000-0003-0046-2056}{Tieguang Zi}\par}
\smallskip
{\small\itshape Department of Physics, Nanchang University, Nanchang 330031, China\\
Center for Relativistic Astrophysics and High Energy Physics, Nanchang University, Nanchang 330031, China\par}
{\small\href{mailto:zitieguang@ncu.edu.cn}{zitieguang@ncu.edu.cn}\par}
\medskip
\begin{minipage}{0.91\linewidth}
\small\textbf{Abstract.} We compute the quasinormal modes of a massive test scalar field
around rotating black holes embedded in dark matter halos.
Using numerical solutions of the Einstein equations with an
anisotropic fluid, we follow the corotating dipole from the
fundamental mode through the fourth overtone. At fixed black hole
spin and scalar mass $\mu$, a more compact halo can lengthen the
lifetime of the fundamental mode while shortening that of the first
overtone. Near extremality, these two modes coalesce at an
exceptional point and exchange when the spin and scalar mass trace
a closed path around it. Increasing the halo compactness shifts the
coalescence to higher spin and lower scalar coupling $\mu M_{\rm BH}$.
A redshifted Kerr model matched to the horizon area and angular
momentum $J$ captures the spin dependence of the damping rates but
predicts that the critical value of $\mu\sqrt{J}$ is unchanged
from vacuum. At compactness $M_{\rm halo}/a_0=10^{-5}$, we find
that this quantity falls below the Kerr prediction by
$4.72\times10^{-5}$ and $3.06\times10^{-5}$ for halo mass ratios
$M_{\rm halo}/M_{\rm BH}=3\times10^{-4}$ and $5\times10^{-4}$,
respectively. The location of the exceptional point thus depends
on the radial distribution of dark matter even at fixed compactness.
\end{minipage}
\par\bigskip
\end{minipage}
}]
\section{Introduction}

How much of a black hole's ringdown is determined by the galaxy
in which it resides? In vacuum the gravitational quasinormal modes
(QNMs) of a Kerr black hole are fixed by its mass and angular
momentum~\cite{Vish,Press,KS,Nollert,BCS,KZreview}. The mass sets
the overall time scale. The dimensionless spin determines the ratios
of oscillation periods and damping times, which form the basis of
black hole spectroscopy~\cite{Detweiler,Dreyer,BertiSpectro,BertiTest}.
A common redshift of all the QNM frequencies can thus be
absorbed into the mass inferred from a ringdown. A change in their
ratios can instead affect whether several modes in the same signal
are consistent with a single Kerr remnant~\cite{GW150914,GW150914tests,London,Giesler,Isi,Baibhav}.

Dark matter provides a useful setting in which to separate these
effects. A halo can contribute appreciably to the gravitational
potential near the hole even if very little of its mass lies within
the region where the waves are trapped. Matter far outside that region
then changes the rate of a local clock relative to a clock at infinity.
Matter closer to the hole can also change the trapping and scattering
of the waves~\cite{VisserDirty,LeungDirty,LeungPert,BCP,CardosoMaselli}.
The relative importance of these effects depends on how the dark matter
is distributed. Density profiles inferred on galactic
scales~\cite{Hernquist,NFW} leave considerable freedom near the hole,
where black hole growth and the capture of particles can reshape the
inner halo~\cite{Gondolo,Sadeghian,Ferrer,Speeney}.

To quantify these effects one needs a spacetime in which the horizon
and the exterior gravitational field respond consistently to the
matter. Relativistic models of black holes in galaxies have made
it possible to study wave propagation, orbital motion, and radiation
in the same geometry~\cite{galaxy,KonoplyaHalo,DuqueHalo,Pezzella}.
The rotating equilibria of Fernandes and Cardoso~\cite{FC} are
particularly useful for this purpose. The halo carries no net angular
momentum, yet its presence changes the relation between the angular
momentum of the hole, the area of its horizon, and the angular velocity
of the horizon. A comparison with Kerr thus depends on which black hole
properties one holds fixed.

Destounis and Fernandes~\cite{DF} illustrated the consequences for the
massless scalar quadrupole. They found that the halo lengthens the
damping time at low spin and can shorten it at high spin. To understand
the reversal, they compared each black hole with a Kerr solution of
equal horizon area and angular momentum. Redshift lengthens all time
scales, while the lower dimensionless spin of the comparison hole
can shorten the damping time of a corotating mode. Near extremality
the damping rate of such a mode can depend strongly enough on spin
for the second effect to dominate. For gravitational perturbations,
Lui and Chung~\cite{LuiChung} likewise found that changes in the inferred
Kerr mass and spin can account for much of the shift in the QNM
frequencies.

The reduced Compton wavelength of a massive scalar field gives us an
independent length scale, $\mu^{-1}$. When this length is comparable
to the gravitational radius of the hole, the scalar mass affects both
the trapping of the wave and its propagation to
infinity~\cite{SimoneWill,Ohashi,KonoplyaMass,KZmass}. For example,
the coupling $\mu\M\simeq0.37$ corresponds to a rest energy of about
$5\times10^{-17}\,{\rm eV}$ for a black hole of mass
$10^6M_\odot$. Although ultralight fields are themselves candidates
for dark matter~\cite{HuiDM}, the scalar and the halo play distinct
roles here. The halo supplies the stress tensor of the stationary spacetime.
Varying the mass of a test scalar then changes the propagation of the
wave on a single, fixed geometry.

The mass threshold at infinity and corotation at the horizon enter
the wave problem in different ways. At large radius
a propagating wave with real $\omega>\mu$ has group velocity
$\sqrt{\omega^2-\mu^2}/\omega$, which decreases as the mass threshold
is approached. At the horizon the relevant quantity is the detuning
$\omega-m\Omega_H$ from corotation. The distinction is especially
important near extremality, where the
surface gravity $\kappa$ becomes small and some corotating modes
have both a detuning and a decay rate of order
$\kappa$~\cite{YangBif,YangNear,RichartzExtreme,CasalsLong}.
A long lifetime can therefore arise even on the outgoing branch
of the spectrum. Distinguishing such a resonance from a quasibound
state requires specifying the boundary condition at infinity.

A striking example of the sensitivity to these two scales occurs
for the corotating Kerr dipole. Cavalcante, Richartz, and Carneiro
da Cunha~\cite{Kerr,details,cascade} found that the fundamental and
first overtone coalesce near $\chi=0.999466$ and $\mu\M=0.370498$,
where $\chi=J/\M^2$ and $\M$ denotes the black hole mass.
Their complex QNM frequencies coincide, and only one independent
mode function remains. On opposite sides of this exceptional point, the branch that becomes
long lived as the hole approaches extremality can originate from
different overtones. This change in the identity of the mode is
reflected in the pattern of crossings and avoided crossings. A closed circuit in spin and scalar mass that
encloses the degeneracy exchanges the two modes.

This property gives a sensitive test of the Kerr interpretation.
A common redshift leaves the condition for equality of the two QNM
frequencies unchanged. Changing the Kerr
mass still changes the dimensionless spin and scalar coupling, but
at fixed angular momentum $J$ and scalar mass $\mu$ these two changes
are linked. Their combination $(\mu\M)\sqrt{J/\M^2}=\mu\sqrt J$
is independent of the mass used to express the spectrum. If the halo
acts only through this Kerr comparison, the critical value of
$\mu\sqrt J$ must remain the same as in vacuum. A displacement of
that value would identify an environmental effect that survives the
freedom to rescale the QNM frequencies.

We test this prediction by varying the spin and scalar mass together
as we increase the halo compactness. A degeneracy that occurs at an
isolated point for a fixed halo can then trace a line in the enlarged
parameter space. Related exceptional lines and resonances have been
studied in other black hole spacetimes and under perturbations of
effective potentials~\cite{YBF,KN,nariai,local}. Here the matter
distribution determines both the near-horizon geometry and the
exterior through which the scalar propagates. By comparing two
families of halos at the same compactness we can ask which aspects
of the displacement depend on the radial distribution of the matter.

This work is arranged as follows. Section~\ref{method} describes the equilibrium, the massive scalar boundary conditions, and the test for coalescence. Section~\ref{results}
first examines the five lowest dipole branches and then follows the
lowest exceptional point away from Kerr. The appendices give the
massless and vacuum benchmarks and the numerical tests of the
degeneracies. We use $G=c=\hbar=1$ and metric signature $(-,+,+,+)$.

\section{Equilibria and scalar resonances}\label{method}

\subsection{The black hole and the halo}\label{background}

We use the stationary, axisymmetric solutions of Ref.~\cite{FC}. In
quasi-isotropic coordinates and with $t$ normalized at infinity, the
metric reads
\begin{align}
 ds^2={}&-A\,dt^2+B(dr^2+r^2d\theta^2)
       +P(d\phi-\varpi\,dt)^2,\label{ansatz}\\
 A={}& f(N_-/N_+)^2,\qquad B=ghN_+^4/f,\nonumber\\
 P={}&gN_+^4r^2\sin^2\theta/f,\qquad \varpi=W/r^2 .
 \label{potentials}
\end{align}
Here $N_\pm=1\pm r_H/r$, the horizon is at $r=r_H$, and $f,g,h,W$
depend on $r$ and $\theta$. The matter has zero angular momentum density.
In the exterior the fluid four-velocity and two unit vectors along the principal
stress directions are
\begin{align}
 u&=A^{-1/2}(\partial_t+\varpi\partial_\phi),\nonumber\\
 e_{\hat\theta}&=(r\sqrt B)^{-1}\partial_\theta,\qquad
 e_{\hat\phi}=P^{-1/2}\partial_\phi .
 \label{fluidframe}
\end{align}
The fluid therefore rotates with the local inertial frames while
$u_\phi=0$. With vanishing radial pressure, the stress tensor is
\begin{equation}
 T^{\mu\nu}=\rho u^\mu u^\nu+
 \sum_{i=\theta,\phi} p_i e_{\hat i}^{\mu}e_{\hat i}^{\nu}.
 \label{fluid}
\end{equation}
The tangential stresses provide support against gravity and need not be
equal away from the axis.

Galactic density profiles constrain the outer halo~\cite{Hernquist,NFW}.
Closer to the hole, accretion and particle capture can substantially
alter the distribution~\cite{Gondolo,Sadeghian,Ferrer,Speeney}.
We hold the density prescription fixed throughout and use the
Hernquist-like model of Ref.~\cite{FC},
\begin{align}
 \rho(r)&=\frac{M_s(a_0+r_H)N_-^2}{2\pi r(r+a_0)^3 b^5},
 \label{density}\\
 (r^2b')'&=-\frac{M_s(a_0+r_H)rN_-^2}{(r+a_0)^3} .
 \label{bprofile}
\end{align}
The auxiliary function $b$ is inherited from the static solution, with
$2r_H b'_H+b_H=0$ and $b(\infty)=1$. The constant $M_s$ sets the
density amplitude and $a_0$ sets its radial scale. The density vanishes
quadratically at the horizon and falls as $r^{-4}$ at infinity. The
stresses required near the horizon can violate the dominant energy
condition~\cite{FC}. The fluid is an effective model of the exterior
gravitational field.

We solve four combinations of $G^\mu{}_\nu=8\pi T^\mu{}_\nu$ together
with $\nabla_\mu T^\mu{}_r=\nabla_\mu T^\mu{}_\theta=0$ for the four
metric potentials and the two pressures~\cite{FC}. We expand deviations
from Kerr in Chebyshev polynomials of a compact radial coordinate and
cosines of even multiples of $\theta$. We impose horizon regularity,
asymptotic flatness, equatorial symmetry, and elementary flatness
$h(r,0)=1$ on the rotation axis. The horizon angular velocity
$\Omega_H=W_H/r_H^2$ is constant. We adjust $W_H$ along each sequence
because holding it fixed would in general change the spin as the halo
varies.

Since $T^t{}_\phi=0$, the angular momentum $J$ measured at infinity
equals the horizon angular momentum. With $A_H$ the horizon area and
$\kappa$ the surface gravity, the horizon Smarr mass and the mass
attributed to the halo are~\cite{FC}
\begin{align}
 \M&=\frac{\kappa A_H}{4\pi}+2\Omega_HJ,\nonumber\\
 M_{\rm halo}&=M_{\rm ADM}-\M .
 \label{masssplit}
\end{align}
We specify each equilibrium by
\begin{equation}
 \chi=\frac{J}{\M^2},\qquad
 q_{\rm h}=\frac{M_{\rm halo}}{\M},\qquad
 \C=\frac{M_{\rm halo}}{a_0}.
 \label{controls}
\end{equation}
Our two sequences obey $q_{\rm h}=\sigma\C$, with $\sigma=30$ or $50$.
At fixed $\M$ and $\C$ the second halo is both more massive and more
extended. Comparing the sequences tests whether compactness alone
determines the spectrum. It does not isolate the effect of changing the
halo mass at fixed scale.

\subsection{Massive scalar perturbations}\label{wave}
We model the dark matter as an anisotropic fluid and take the
background value of the independent scalar field to vanish.
The scalar stress tensor is then quadratic in the perturbation,
so the metric and the fluid remain unperturbed at linear order.
For a minimally coupled scalar of mass $\mu$ we write
\begin{align}
 (\nabla^\nu\nabla_\nu-\mu^2)\delta\Phi&=0,\nonumber\\
 \delta\Phi&=e^{-i\omega t+im\phi}\Psi(r,\theta).
 \label{KGcov}
\end{align}
We define the scalar coupling $\alpha=\mu\M$ and write the
dimensionless QNM frequency as $\Omega=\omega\M$. With $\mathcal V=\sqrt{-\det g_{\mu\nu}}=Br\sqrt{AP}$,
the wave equation becomes
\begin{align}
 0={}&\frac{1}{\mathcal V}\partial_r\!\left(
   \frac{\mathcal V}{B}\partial_r\Psi\right)
 +\frac{1}{\mathcal V}\partial_\theta\!\left(
   \frac{\mathcal V}{Br^2}\partial_\theta\Psi\right)\nonumber\\
 &+\left[\frac{(\omega-m\varpi)^2}{A}
 -\frac{m^2}{P}-\mu^2\right]\Psi .
 \label{kg}
\end{align}
Only $m$ and equatorial parity remain exact angular labels in the halo.
We follow the even, corotating sector that reduces to $\ell=m=1$ in
Kerr. The halo couples this dipole to higher multipoles of the same
symmetry.

The phase of an ingoing wave at the horizon depends on its detuning
$\omega-m\Omega_H$ from corotation. In the coordinate $x=1-r_H/r$
the tortoise coordinate behaves as $r_*=\kappa^{-1}\ln x+O(1)$
near the horizon. At infinity the scalar mass introduces a propagation
threshold, and the long-range gravitational field contributes a
logarithmic phase. The outgoing wave number and the coefficient of
the logarithm are
\begin{equation}
 k^2=\omega^2-\mu^2,\qquad
 \beta=\frac{M_{\rm ADM}(2\omega^2-\mu^2)}{k}.
 \label{outmom}
\end{equation}
A wave reaching infinity
probes the monopole of the entire spacetime, whereas $\M$ measures the
horizon contribution. We impose the two radiation conditions and
regularity on the axis by factoring out
\begin{align}
 \Psi={}&(\sin\theta)^{|m|}
 x^{-i(\omega-m\Omega_H)/\kappa}\,e^{ikr}\nonumber\\
 &\times (r/\M)^{i\beta-1}U(r,\theta).
 \label{factored}
\end{align}
The remaining function is regular at the horizon and on the axis, has
a finite outgoing limit at infinity, and satisfies $\partial_\theta U=0$
at the equator for the even dipole.

We continue $k$ from positive real values for real $\omega>\mu$ to
the complex resonance on the outgoing sheet. A damped mode may then
grow along the real radial axis. Imposing exponential decay at infinity
instead selects the quasibound spectrum, which includes superradiantly
unstable states~\cite{Zouros,DetweilerMass,Dolan,Furuhashi,Witek,DolanTime,Shlapentokh,Britoreview}.
The sign of $\operatorname{Re}\omega-\mu$ alone cannot distinguish the
two boundary conditions. The same distinction applies to massive
vector fields~\cite{RosaDolan,ProcaQNM}. The branch points at $\omega=\pm\mu$ also
contribute to late-time tails~\cite{Price,LeaverGreen,HodPiran,Koyama,BurkoKhanna}.
We keep all contours in the complex $\omega$ plane away from both
thresholds so that the
branching discussed below occurs in the physical parameters of an
isolated pair of poles.

\subsection{QNM frequencies and exceptional points}\label{qnmsolve}

For a generic complex $\omega$, a wave ingoing at the horizon contains
an incoming component at infinity. A QNM frequency is a value of
$\omega$ for which a nonzero ingoing solution has vanishing incoming
amplitudes in every angular channel at infinity. We
adapt the collocation and radial matching methods used for a massless
field in Ref.~\cite{DF}. The massless collocation problem is quadratic in $\omega$. For $\mu\ne0$, the momentum and the logarithmic phase
in Eq.~(\ref{outmom}) depend on the choice of radiation sheet, which
we keep fixed throughout each root search. Both methods use the same
numerical geometry. We test the resolution of that geometry separately
in Appendix~\ref{accuracy}.

In the first calculation we collocate the equation for $U$ in $x$
and $y=\cos\theta$. Its nodal values form a nonzero vector $u$ satisfying
\begin{equation}
 L(\Omega,p)u=0,\qquad p=(\chi,\alpha,\C,q_{\rm h}).
 \label{waveproblem}
\end{equation}
For s single mode we solve this nonlinear eigenvalue
problem~\cite{GuttelTisseur} by Newton iteration. We fix one nonzero
component of $u$ to unity and vary the remaining components together
with $\Omega$. In the second calculation we expand the
field in angular functions and evaluate the ingoing series at a
matching radius. We solve the exterior radiation problem with the same
field values there. A linear combination of the ingoing solutions is a
mode if its radial derivative also matches in every channel.

We assign the overtone index $n$ from the separated Kerr problem and
follow each complex root continuously along the specified path. For our
time convention a damped mode has $\gamma_n=-\operatorname{Im}\Omega_n>0$.
Two modes can have equal damping rates while the real parts of their QNM frequencies remain distinct. Ordering the modes by lifetime at each step would interchange their labels at such a crossing.

To investigate the occurrence of exceptional points in the
massive scalar QNM spectrum, we consider two neighboring
modes with QNM frequencies $\Omega_A$ and $\Omega_B$.
We assume that the pair remains spectrally isolated from
the other modes and that both modes satisfy the same
outgoing radiation condition at infinity. As the black
hole spin and scalar mass vary, the two QNM frequencies
may approach one another in the complex plane. A crossing
of their real or imaginary parts alone, however, does not
imply a degeneracy of the spectrum.

To characterize the separation between the two modes, we
introduce the mean QNM frequency and the complex
discriminant~\cite{Kerr,cascade,YBF},
\begin{equation}
 \bar{\Omega}=\frac{\Omega_A+\Omega_B}{2},
 \qquad
 D=(\Omega_A-\Omega_B)^2 .
 \label{disc}
\end{equation}
The advantage of this parametrization is that both
$\bar{\Omega}$ and $D$ are invariant under the interchange
of the two modes. Consequently, they remain locally
single-valued even when the individual QNM frequencies
exhibit a square-root branch point in parameter space.

The discriminant also provides a convenient way to
distinguish different types of crossings in the QNM
spectrum. When the two modes have identical damping rates
but distinct oscillation frequencies, $D$ is real and
positive. Conversely, when their oscillation frequencies
coincide but their damping rates differ, $D$ is real and
negative. A degeneracy of the complex QNM frequencies
therefore requires the simultaneous vanishing of
$\operatorname{Re}D$ and $\operatorname{Im}D$.
This condition explains why two independent physical
parameters are generally required to locate an exceptional
point.

For a given halo configuration, we choose the dimensionless
black hole spin $\chi$ and scalar coupling $\alpha$ as the
two independent parameters. We first compute the two QNM
frequencies along a closed contour $\Gamma$ in the
$(\chi,\alpha)$ plane and evaluate the winding number
of the discriminant around the origin,
\begin{equation}
 w=\frac{1}{2\pi}\oint_{\Gamma}d\arg D .
 \label{winding}
\end{equation}
Provided that the two QNM frequencies remain distinct
along $\Gamma$, the winding number measures the total
change in the phase of $D$ over one complete circuit.
A winding number $w=\pm1$ indicates that the contour
encloses a candidate exceptional point and motivates a
more detailed search within the enclosed region.

We obtain an initial estimate of the critical parameters
$(\chi_{\ep},\alpha_{\ep})$ by fitting the real and
imaginary parts of $D$ to linear functions of $\chi$ and
$\alpha$ in the vicinity of the candidate degeneracy.
The intersection of the two curves
$\operatorname{Re}D=0$ and $\operatorname{Im}D=0$
provides an estimate of its location. Evaluating
$\bar{\Omega}$ at this intersection yields the initial
estimate of the degenerate QNM frequency $\Omega_{\ep}$.

To determine the exceptional point more accurately, we
introduce a characteristic function $F(\Omega,p)$ whose
zeros coincide with the QNM frequencies of the discretized
wave equation. The construction of $F$ for both numerical
methods is described in Appendix~\ref{matching}. An
isolated QNM corresponds to a simple zero of $F$, whereas
the coalescence of two QNM frequencies corresponds to a
multiple zero. We therefore solve the coupled equations
\begin{equation}
 F(\Omega,p)=0,\qquad
 \partial_\Omega F(\Omega,p)=0 .
 \label{double}
\end{equation}
These two complex equations constitute four real equations
for the four unknowns
$(\operatorname{Re}\Omega,\operatorname{Im}\Omega,
\chi,\alpha)$ at fixed halo parameters.

The coincidence of two QNM frequencies is necessary but
insufficient to establish an exceptional point. The
corresponding mode functions must also coalesce. We
therefore verify that $F_{\Omega\Omega}\ne0$ and that
the wave operator $L(\Omega_{\ep},p_{\ep})$ possesses
a one-dimensional null space. The first condition ensures
that the characteristic function has a zero of order two,
while the second establishes that only one linearly
independent mode function exists at the degeneracy.
Together, these conditions identify a second-orderexceptional point~\cite{GuttelTisseur,EPHeiss,Rotter,Zhao:2026nce}.

The local behavior of the QNM spectrum follows from
expanding the characteristic function about the
exceptional point. Since both $F$ and $F_\Omega$ vanish
there, the leading dependence on the QNM frequency is
quadratic, whereas the dependence on a generic variation
of the physical parameters is linear. Writing
$\delta p_j=p_j-p_{j,\ep}$, we obtain
\begin{align}
 \Omega_\pm
 &=\bar{\Omega}\pm\frac{1}{2}\sqrt{D},
 \nonumber\\
 D&=\sum_j D_j\,\delta p_j
 +O(|\delta p|^2),
 \nonumber\\
 D_j&=-8\left.
 \frac{\partial_{p_j}F}
 {\partial_\Omega^2 F}
 \right|_{\ep}.
 \label{unfold}
\end{align}
Equation~(\ref{unfold}) reveals the characteristic
square-root dependence of the QNM frequencies on the
physical parameters near an exceptional point. In
particular, a small perturbation transverse to the
degeneracy generically produces a QNM frequency splitting
proportional to the square root of the perturbation.
This behavior underlies the enhanced spectral sensitivity
of nearly degenerate modes.

An important consequence of this square-root structure is
the exchange of the two modes under a closed variation of
the physical parameters~\cite{EPHeiss,Dembowski,
HeissHarney,Rotter,Miri}. For a contour with $|w|=1$,
the phase of $D$ changes by $\pm2\pi$ after one circuit.
Consequently, $\sqrt{D}$ changes sign, and
Eq.~(\ref{unfold}) implies that $\Omega_+$ and $\Omega_-$
are interchanged. A second circuit restores their original
values. We verify this behavior numerically by continuously
following both QNM frequencies along two successive
circuits without reordering them according to their
damping rates. This procedure provides a complementary
test of the branch-point structure of the QNM spectrum.
The continuation describes a sequence of stationary
black hole configurations, and its interpretation differs
from the dynamical evolution of a perturbation in a
time-dependent spacetime~\cite{BerryUzdin,Doppler,XuEP}.

Having identified an exceptional point for a given halo,
we next investigate how its location changes with the
halo compactness. Along each equilibrium sequence,
$q_{\rm h}=\sigma\C$, the QNM spectrum depends on three
independent parameters $(\chi,\alpha,\C)$. Since the
coalescence of two complex QNM frequencies imposes two
real conditions, an exceptional point in the
$(\chi,\alpha)$ plane generically extends into an
exceptional line in the three-dimensional parameter
space~\cite{KN,nariai}.

More precisely, provided that $\operatorname{Im}(D_\chi^*D_\alpha)\ne0$, the equations
$\operatorname{Re}D=\operatorname{Im}D=0$ determine
$\chi_{\ep}$ and $\alpha_{\ep}$ locally as functions of
$\C$. Starting from a previously determined exceptional
point, we use the linear expansion in Eq.~(\ref{unfold})
to estimate the changes in the critical spin and scalar
coupling following a small variation of the halo
compactness. Along the chosen equilibrium sequence, the
corresponding derivative of the discriminant is
$dD/d\C=D_{\C}+\sigma D_{q_{\rm h}}$ at fixed $\chi$
and $\alpha$. We then refine the predicted location by
solving Eq.~(\ref{double}) and repeat the mode-exchange
test. Successive applications of this procedure allow
us to trace the exceptional line and quantify its
displacement from the vacuum Kerr spectrum.

A surface of constant black hole spin generically
intersects an exceptional line at isolated points.
Accordingly, for a fixed value of $\chi$, we search for
these intersections by varying the halo compactness
$\C$ and the scalar coupling $\alpha$ simultaneously.

\subsection{A Kerr prediction for the critical scalar coupling}
\label{predictionsec}

The presence of a dark matter halo modifies the QNM spectrum
through two closely related effects. The gravitational potential
of the halo introduces a redshift between the vicinity of the
black hole and spatial infinity, while the gravitational field
of the surrounding matter modifies the geometry in which the
scalar perturbations propagate. An important question is whether
the displacement of an exceptional point can be understood
entirely in terms of the gravitational redshift and the
corresponding changes in the effective Kerr parameters.

For massless scalar perturbations, Destounis and
Fernandes~\cite{DF} showed that much of the environmental
shift in the QNM frequencies can be understood by comparing
the black hole embedded in a dark matter halo with a vacuum
Kerr black hole possessing the same horizon area $A_H$ and
angular momentum $J$. We extend this prescription to massive
scalar perturbations and investigate its implications for
the location of exceptional points.

The mass of the corresponding Kerr black hole follows from
the mass formula,
\begin{equation}
 M_\K^2=\frac{A_H}{16\pi}+\frac{4\pi J^2}{A_H}.
\end{equation}
In general, $M_\K$ differs from the horizon Smarr mass $\M$
of the black hole embedded in the halo. Introducing the
dimensionless ratio $Z=\M/M_\K$, the spin and scalar
coupling of the comparison Kerr black hole become
\begin{align}
 \chi_\K&=\frac{J}{M_\K^2}=Z^2\chi,
 \nonumber\\
 \alpha_\K&=\mu M_\K=\frac{\alpha}{Z}.
 \label{map}
\end{align}
These relations follow directly from matching the horizon
area and angular momentum while retaining the same physical
scalar mass $\mu$. The second relation is particularly
important for massive scalar perturbations, since changing
the black hole mass also changes the ratio of the
gravitational radius to the Compton wavelength of the
scalar field.

Following Ref.~\cite{DF}, we approximate the spacetime
in the region where the perturbation is predominantly
trapped by the corresponding Kerr geometry, with the
local time coordinate related to the asymptotic time
coordinate through $T=Zt$. Within this approximation,
the dimensionful QNM frequencies satisfy
$\omega_{{\rm pred},n}=Z\omega_{\K,n}$.
Expressing the QNM frequencies in units of the horizon
mass $\M$, we obtain
\begin{equation}
 \Omega_{{\rm pred},n}
 =Z^2\Omega_{\K,n}\left(Z^2\chi,\frac{\alpha}{Z}\right),
 \label{prediction}
\end{equation}
where $\Omega_{\K,n}=M_\K\omega_{\K,n}$ denotes the
dimensionless QNM frequency of the $n$th Kerr overtone.
One factor of $Z$ accounts for the gravitational redshift
between the trapping region and spatial infinity, while
the other arises from the conversion between the two
black hole mass scales.

Equation~(\ref{prediction}) generalizes the massless
prescription of Ref.~\cite{DF} by incorporating the
dependence of the Kerr QNM spectrum on the scalar coupling.
Its validity relies on the assumption that the effects of
the halo on wave propagation can be adequately captured
by the corresponding Kerr geometry and a common redshift
factor. Additional modifications of the effective trapping
region and the scattering of scalar waves by the extended
matter distribution can introduce departures from this
approximation.

The existence of exceptional points provides a particularly
sensitive test of this prescription. Consider two QNMs
that coalesce in the vacuum Kerr spectrum at
$(\chi_{\vac},\alpha_{\vac})$. Substituting
Eq.~(\ref{prediction}) into the definition of the
discriminant in Eq.~(\ref{disc}), we obtain
\begin{equation}
 D_{\rm pred}(\chi,\alpha)
 =Z^4D_\K\left(Z^2\chi,\frac{\alpha}{Z}\right),
\end{equation}
where $D_\K$ is the discriminant of the corresponding
pair of Kerr QNM frequencies. Since the common redshift
factor is nonzero, the condition for coalescence is
determined entirely by the arguments of $D_\K$.
Consequently, the exceptional point predicted by the
Kerr prescription must satisfy
\begin{align}
 Z_{\ep}^2\chi_{\ep}&=\chi_{\vac},
 \nonumber\\
 \frac{\alpha_{\ep}}{Z_{\ep}}&=\alpha_{\vac},
\end{align}
where $Z_{\ep}$ denotes the value of $Z$ evaluated at
the predicted exceptional point.

Eliminating $Z_{\ep}$ between these two relations yields a simple prediction for the displacement of the exceptional point,
\begin{equation}
 \alpha_{\ep}
 =\alpha_{\vac}
 \sqrt{\frac{\chi_{\vac}}{\chi_{\ep}}}.
 \label{criticalcoupling}
\end{equation}
Thus, within the Kerr prescription, an increase in the
critical black hole spin must be accompanied by a
corresponding decrease in the critical scalar coupling.
The magnitude of this decrease is fixed by the vacuum
Kerr spectrum, independently of the explicit dependence
of the redshift factor on the halo parameters.

The physical content of Eq.~(\ref{criticalcoupling}) becomes particularly transparent upon introducing the dimensionless combination
\begin{equation}
 \Iep\equiv\alpha_{\ep}\sqrt{\chi_{\ep}}
 =\mu_{\ep}\sqrt{J_{\ep}} .
 \label{invariant}
\end{equation}
The Kerr prescription predicts that this quantity retains its vacuum value along the exceptional line,
\begin{equation}
 \Iep=\mathcal I_{\vac}
 \equiv\alpha_{\vac}\sqrt{\chi_{\vac}}.
 \label{invariantprediction}
\end{equation}
The explicit dependence on the black hole mass cancels
in Eq.~(\ref{invariant}). This cancellation allows us
to test the Kerr prescription without specifying a
particular mass normalization or independently estimating
the gravitational redshift.

In the following, we quantify departures from this
prediction through
\begin{equation}
 \dI=\Iep-\mathcal I_{\vac}.
 \label{invariantshift}
\end{equation}
A nonvanishing $\dI$, provided that it exceeds the
numerical uncertainties, indicates that the displacement
of the exceptional point cannot be fully accounted for
by the gravitational redshift and the associated
rescaling of the Kerr parameters at fixed $J$ and $\mu$.
Such a displacement provides a measure of the influence
of the surrounding matter on the relative spectral
behavior of the two coalescing modes. Comparing $\dI$
for halos with the same compactness but different mass
distributions further allows us to investigate whether
the location of the exceptional point is sensitive to the radial structure of the dark matter halo.

\section{Results}\label{results}

\subsection{Massive scalar quasinormal modes}\label{survey}
We first show the massive QNMs on a rotating numerical black hole with DM halo in this subsection. At $\chi=0.98$ and $\alpha=0.35$, all five corotating dipole modes in Table~\ref{tab:poles} oscillate more slowly and decay more rapidly
in the most compact dark matter halo than in the most dilute one.
A common gravitational redshift would lengthen the oscillation period
and the damping time in the same proportion. We can test this
possibility by counting the oscillations completed as the amplitude
falls by a factor of $e$,
\begin{equation}
 \mathcal N_n=\frac{\operatorname{Re}\Omega_n}{2\pi\gamma_n},
 \qquad \gamma_n=-\operatorname{Im}\Omega_n .
 \label{cycles}
\end{equation}
A rescaling of time leaves $\mathcal N_n$ unchanged, yet the
fundamental completes $1.77$ cycles at $\C=10^{-6}$ and only
$1.05$ at $\C=0.1$.

The halo also changes how rapidly the overtones fade relative to
the fundamental. Over one fundamental period, the amplitude ratio of
the first overtone to the fundamental is multiplied by
$\exp[-2\pi(\gamma_1-\gamma_0)/\operatorname{Re}\Omega_0]$.
The ratio thus retains $36\%$ of its initial value in the dilute
halo and only $10\%$ in the more compact halo. The QNM frequencies fix this
relative decay, while the initial perturbation determines the
excitation of each mode.

\begin{table}[!htb]
\caption{QNM frequencies $\Omega_n=\M\omega_n$ of the corotating
massive scalar dipole ($\ell=m=1$) at $\chi=0.98$ and $\alpha=0.35$
along $q_{\rm h}=30\C$. We give five decimal places for comparison.
The largest variation among the numerical settings used for these
entries is approximately $10^{-4}$.}
\label{tab:poles}
\par\smallskip\centering\small
\begin{tabular}{clrrr}\hline
$n$ & Component & $\C=10^{-6}$ & $10^{-2}$ & $10^{-1}$\\
\hline
0 & $\operatorname{Re}\Omega$ & $0.49770$ & $0.47190$ & $0.35818$ \\
 & $\operatorname{Im}\Omega$ & $-0.04466$ & $-0.05298$ & $-0.05431$ \\[2pt]
1 & $\operatorname{Re}\Omega$ & $0.48345$ & $0.45642$ & $0.32867$ \\
 & $\operatorname{Im}\Omega$ & $-0.12556$ & $-0.15745$ & $-0.18298$ \\[2pt]
2 & $\operatorname{Re}\Omega$ & $0.47367$ & $0.43970$ & $0.30123$ \\
 & $\operatorname{Im}\Omega$ & $-0.20109$ & $-0.25985$ & $-0.33008$ \\[2pt]
3 & $\operatorname{Re}\Omega$ & $0.46549$ & $0.42715$ & $0.28032$ \\
 & $\operatorname{Im}\Omega$ & $-0.27952$ & $-0.36519$ & $-0.48129$ \\[2pt]
4 & $\operatorname{Re}\Omega$ & $0.45873$ & $0.41666$ & $0.26390$ \\
 & $\operatorname{Im}\Omega$ & $-0.35918$ & $-0.47245$ & $-0.63256$ \\\hline
\end{tabular}

\end{table}

\begin{figure}[tbp]
\centering
\includegraphics[width=\linewidth]{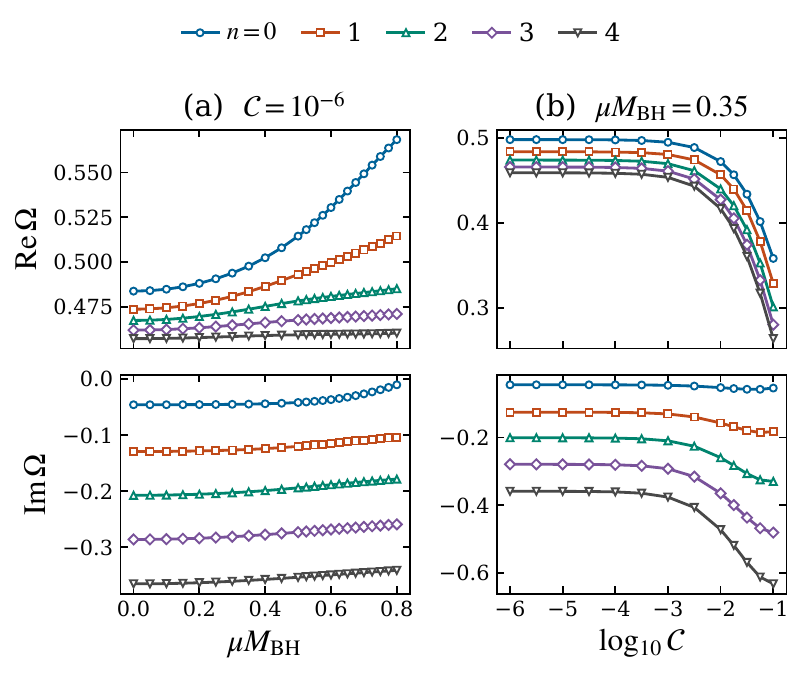}
\caption{Corotating dipole QNM frequencies
at $\chi=0.98$ along $q_{\rm h}=30\C$. (a) Dependence on the scalar
coupling at fixed $\C=10^{-6}$. (b) Dependence on the halo compactness
at fixed $\alpha=0.35$. The lower panels show the signed imaginary
parts, so a shift toward zero corresponds to a longer damping time.}\label{complex}
\end{figure}

Figure~\ref{complex}(a) isolates the effect of the scalar mass by
keeping the other background parameters fixed. At $\C=10^{-6}$, increasing $\alpha$
from $0.20$ to $0.80$ lengthens the damping time $\tau_n=\M/\gamma_n$
by a factor of $4.45$ for the fundamental. The effect weakens
with increasing overtone number. The damping time grows by only $6\%$ for $n=4$.

This change in lifetime occurs at fixed horizon angular velocity
and surface gravity. The scalar mass affects wave propagation
throughout the exterior, as can be seen by multiplying Eq.~(\ref{kg})
by $A$. The resulting mass term $-A\mu^2$ vanishes at the horizon
but approaches $-\mu^2$ at infinity, where it sets the propagation
threshold. At $\alpha=0.80$ the slowly damped fundamental has
$\Omega_0\simeq0.5683-0.0102i$.
Although $\operatorname{Re}\Omega_0<\alpha$, the outgoing branch of
Eq.~(\ref{outmom}) gives $\M k\simeq0.0103-0.5633i$. The asymptotic
factor $e^{ikr}$ grows along the real radial axis, which distinguishes
this resonance from a quasibound state~\cite{Dolan}.

Changing the halo at fixed $\alpha=0.35$ has the largest fractional
effect on the damping of the higher overtones [Fig.~\ref{complex}(b)].
Between $\C=10^{-6}$ and $0.1$, the ratio $\gamma_4/\gamma_0$
rises from $8.04$ to $11.65$. The fundamental damping rate itself
varies nonmonotonically. It reaches $\gamma_0\simeq0.0580$ at
$\C\simeq0.056$ and then falls to $0.0543$ at $\C=0.1$, still
above its dilute-halo value of $0.0447$.

\begin{figure*}[tbp]
\centering
\includegraphics[width=.93\textwidth]{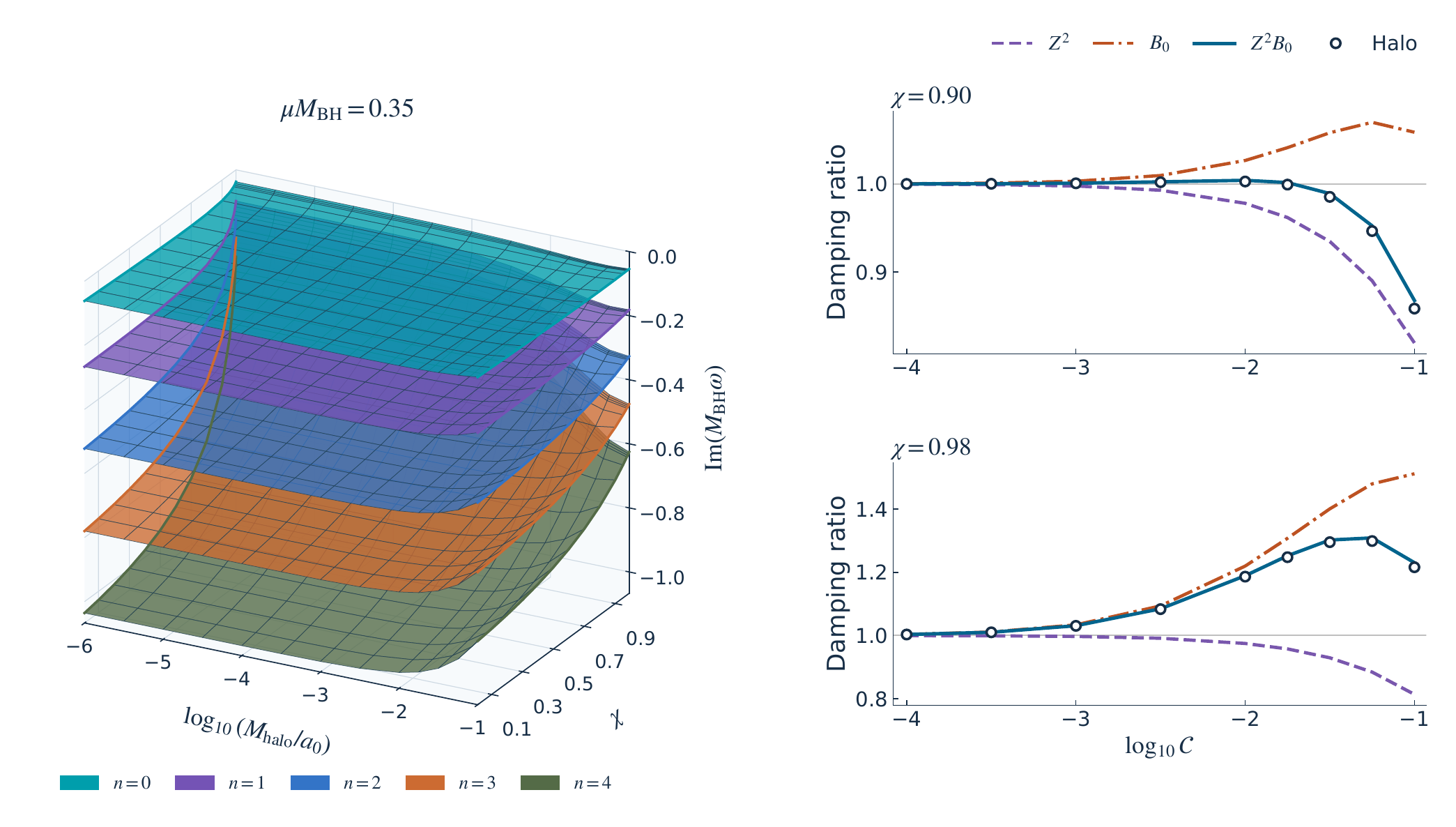}
\caption{Damping of the corotating dipole at
$\alpha=0.35$ along $q_{\rm h}=30\C$. The left panel shows
$\operatorname{Im}\Omega_n$ for $n=0,\ldots,4$. The right panels
compare the fundamental damping rate with its Kerr value at the
same $\chi$ and $\alpha$. Circles show the numerical results for
the halo. The curves show the two factors in Eq.~(\ref{balance})
and their product. Ratios above unity indicate faster decay than
in Kerr.}\label{spin}
\end{figure*}

The effect of the halo on damping can even change sign from one
mode to the next. At $\chi=0.95$ and $\alpha=0.35$, the fundamental
damping rate is $2.2\%$ smaller at $\C=0.1$ than at $\C=10^{-6}$,
whereas the first overtone damping rate is $11.5\%$ larger.
At $\chi=0.98$ both modes decay faster in the more compact halo.
The reversal of the damping shift found for the massless scalar
quadrupole~\cite{DF} thus extends to the massive dipole, with a
transition spin that depends on the overtone.

To understand the reversal, we divide the damping rate predicted by
Eq.~(\ref{prediction}) by its Kerr value at the same $\chi$ and $\alpha$,
\begin{equation}
 \frac{\gamma_{{\rm pred},n}}{\gamma_{\K,n}(\chi,\alpha)}
 =Z^2 B_n,\qquad
 B_n=\frac{\gamma_{\K,n}(Z^2\chi,\alpha/Z)}
             {\gamma_{\K,n}(\chi,\alpha)} .
 \label{balance}
\end{equation}
The common factor $Z^2<1$ weakens damping. Matching the horizon area
and angular momentum also selects a Kerr black hole with a lower
dimensionless spin, $\chi_\K=Z^2\chi$. At high spin, the damping rate
of a corotating mode can fall steeply as the spin increases. The
lower comparison spin can then enhance damping enough to overcome
the redshift. This occurs when $B_n>Z^{-2}$.

The change in scalar coupling can partly offset this enhancement. To isolate its
contribution, we evaluate the numerator of $B_n$ at two couplings
for the same comparison spin. For $\chi=0.98$ and $\C=0.1$ we find
$\chi_\K\simeq0.798$. Using $\alpha=0.35$ at this spin would describe
a lighter scalar because $M_\K>\M$. Using $\alpha_\K=\alpha/Z
\simeq0.388$ to preserve the physical mass $\mu$ lowers the Kerr
damping rate relative to that auxiliary calculation by $4.8\%$
for the fundamental and $2.1\%$ for the first overtone.

The right panels of Fig.~\ref{spin} show why the net effect changes
sign. At $\C=0.1$, $Z^2$ is nearly the same for $\chi=0.90$ and
$0.98$ ($0.820$ and $0.814$), whereas $B_0$ rises from $1.06$
to $1.51$. The predicted damping ratios are $0.868$ and $1.231$,
compared with $0.859$ and $1.216$ in the full calculation.

Predicting a coalescence is more demanding. Even if the model reproduces both damping rates accurately, a small error in the relative position of the two poles can shift the values of $\chi$ and $\alpha$ at which their complex QNM frequencies coincide.

\begin{figure*}[tbp]
\centering
\includegraphics[width=.99\textwidth]{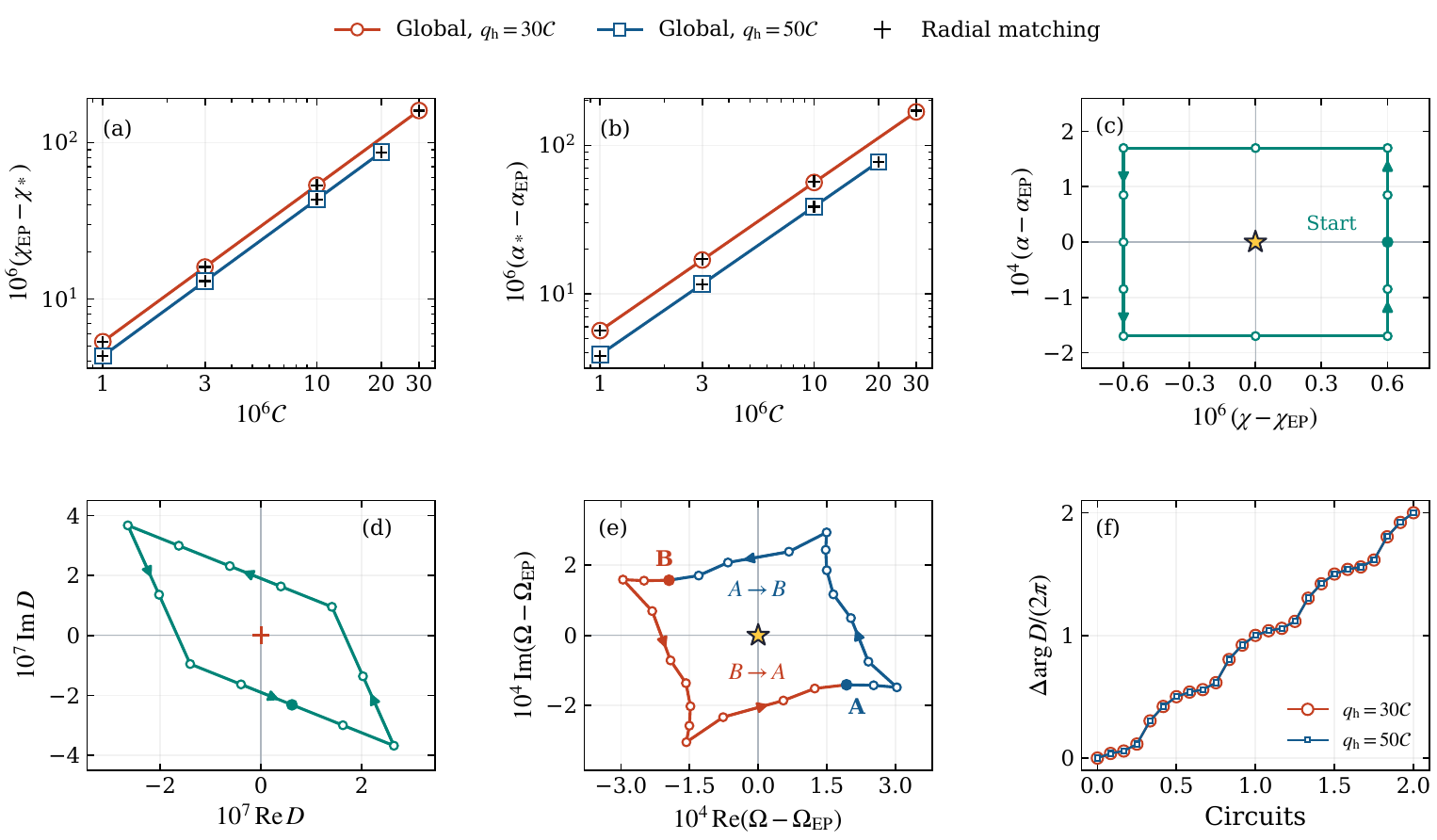}
\caption{The lowest dipole degeneracy.
Panels (a) and (b) show the changes in critical spin and coupling from
Kerr. Open symbols and crosses denote collocation and radial matching,
respectively. Panel (c) shows a path in spin and coupling at
$\C=10^{-5}$ and $q_{\rm h}=3\times10^{-4}$. Subscripts $*$ in (a) and (b) denote the Kerr limit. The dot marks the starting
point. In (d) the squared QNM frequency difference winds once about the
origin, while in (e) the two roots exchange places in the complex
$\Omega$ plane. Stars in (c) and (e) mark the coalescence. Panel (f)
shows the accumulated phase over two circuits at $\C=10^{-5}$ on both
halo sequences. The curves nearly coincide.}\label{line}
\end{figure*}

\subsection{Exceptional points in the dipole spectrum}\label{lineSection}

\subsubsection{Coalescence of the fundamental mode and the first overtone}

The fundamental mode and first overtone of the corotating scalar
dipole still coalesce when a dilute dark matter halo surrounds the
black hole. The halo shifts the coalescence to higher spin and
smaller scalar coupling [Fig.~\ref{line}(a),(b)]. This feature lies
beyond the upper spin limit of our initial survey. For $\chi\leq0.99$,
the discriminant $D$ has zero net winding on every grid face that
satisfies the criteria in Appendix~\ref{windtest}. The finite
resolution of that survey leaves open the possibility of additional
degeneracies.

The Kerr spectrum gives a physical reason to look closer to
extremality. As the surface gravity $\kappa$ tends to zero, some
corotating modes approach the horizon frequency $m\Omega_H$ with
$\omega-m\Omega_H=O(\kappa)$, while others retain a finite damping
rate~\cite{YangGeo,YangBif,YangNear,RichartzExtreme,CasalsLong}.
For the massive scalar dipole, the limiting behavior of the
fundamental depends on the scalar coupling. For fixed $\alpha$ just below the
critical value $\alpha_{\vac}$, its damping rate tends to zero as
$\chi\to1$. Just above $\alpha_{\vac}$, the damping rate approaches
a nonzero limit. The transition
occurs at the exceptional point of the fundamental and first
overtone~\cite{Kerr,details,cascade}.

Solving the separated Kerr equations, we recover this exceptional
point at
\begin{align}
 (\chi_{\vac},\alpha_{\vac})&=(0.999465980,0.37049814),\nonumber\\
 \Omega_{\vac}&=0.50582980-0.02310129i .
 \label{vacuumep}
\end{align}
The coalescence occurs at finite damping. At this point
$(\omega-m\Omega_H)/\kappa\simeq1.38-1.46i$, so both the detuning
from corotation and the damping rate are comparable to the surface
gravity. By contrast, the distance to the scalar mass threshold is
$|\Omega_{\vac}-\alpha_{\vac}|\simeq0.137$. The two resonances
therefore merge well away from the branch point of the outgoing
wave number.

Starting from Eq.~(\ref{vacuumep}), we follow the double root as
we increase the halo compactness along $q_{\rm h}=30\C$. For
$\C=10^{-5}$ and $q_{\rm h}=3\times10^{-4}$, radial matching gives
\begin{align}
 (\chi_{\ep},\alpha_{\ep})&\simeq(0.99951936,0.370441),\nonumber\\
 \Omega_{\ep}&\simeq0.5058020-0.0231016i .
 \label{exampleep}
\end{align}
Relative to Kerr, the critical spin increases by $5.34\times10^{-5}$
and the critical coupling decreases by $5.7\times10^{-5}$. Both
shifts exceed the changes under numerical refinement. The change
in the common damping rate, about $3\times10^{-7}$, is comparable
to the numerical spread (Table~\ref{global}).

Two modes can share a complex QNM frequency and still have
independent field profiles. To determine whether the profiles
also coalesce, we repeat the search by global collocation on the
same stationary backgrounds. Solving Eq.~(\ref{double}) yields
a root with $F_{\Omega\Omega}\ne0$. At fixed physical parameters, the phase of $\det L$
advances by $4\pi$ around a small contour in the complex $\Omega$
plane, consistent with two zeros counted with multiplicity.
Only one singular value of $L$ is consistent with zero
(Appendix~\ref{localEP}). The double root therefore admits a single
mode function up to normalization, which identifies a second-order
exceptional point.

Panels (c)--(f) of Fig.~\ref{line} show what happens when we encircle
the degeneracy in the $(\chi,\alpha)$ plane at fixed halo
parameters. We follow both QNM frequencies continuously, without
reordering them by damping rate. As $D$ winds once around the origin, the square
root in Eq.~(\ref{unfold}) changes sign. The branch starting at
$A$ ends at $B$ and vice versa. A second circuit restores the
original assignment.

As a control, we compare two collocation paths with the same
starting point. Only the path enclosing the degeneracy exchanges
the modes. On the other path, each QNM frequency returns to its
initial value after one circuit to within $5\times10^{-10}$.
Exchanging the labels would give a mismatch of $5.6\times10^{-4}$.
The two paths thus recover the same spectrum but assign the
overtone labels differently. This path dependence concerns the
continuation of stationary modes and makes no assumption about
the evolution of a scalar field in a changing spacetime.

\begin{figure}[tbp]
\centering
\includegraphics[width=\linewidth]{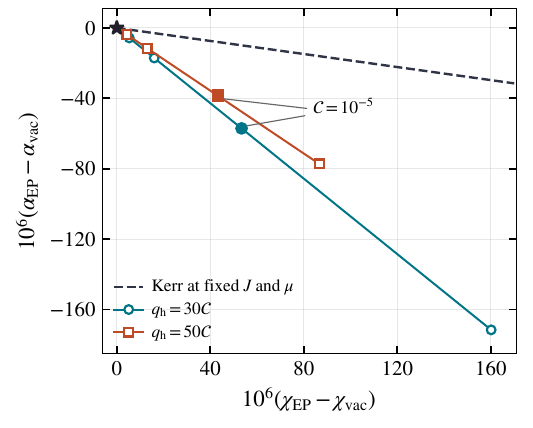}
\caption{Critical scalar coupling versus spin,
relative to the vacuum point. The dashed curve is the necessary
condition $\alpha_{\ep}=\mathcal I_{\vac}/\sqrt{\chi_{\ep}}$
from Eq.~(\ref{invariant}). Symbols denote matched solutions. Lines
joining points on the same halo sequence guide the eye. The star denotes vacuum Kerr. The two
filled points have the same compactness $\C=10^{-5}$. The
vertical distance from the dashed curve measures the part of the
coupling shift that the change of mass scale cannot explain.}\label{critical}
\end{figure}

\begin{table*}[t]
\caption{The lowest exceptional point of the corotating dipole from radial
matching. The two blocks correspond to $q_{\rm h}=30\C$ and $50\C$.
The last column measures the departure of $\mu_{\ep}\sqrt{J_{\ep}}$
from the vacuum value. It would vanish under Eq.~(\ref{prediction}).
Extra digits distinguish the results from collocation in
Table~\ref{global} and do not represent the absolute accuracy.}
\label{lineTable}
\par\smallskip\centering\small\begin{tabular}{ccccrrr}\hline
$10^6\C$ & $10^6q_{\rm h}$ & $\chi_{\ep}$ & $\alpha_{\ep}$ &
$\operatorname{Re}\Omega_{\ep}$ & $\operatorname{Im}\Omega_{\ep}$ & $10^6\dI$\\\hline
1&30&0.9994713174&0.37049246&0.50582703&$-0.02310133$&$-4.69$\\
3&90&0.9994819930&0.37048104&0.50582147&$-0.02310139$&$-14.13$\\
10&300&0.9995193582&0.37044105&0.50580203&$-0.02310159$&$-47.19$\\
30&900&0.9996261196&0.37032659&0.50574648&$-0.02310215$&$-141.85$\\
\hline
1&50&0.9994703116&0.37049432&0.50582756&$-0.02310130$&$-3.02$\\
3&150&0.9994789760&0.37048659&0.50582308&$-0.02310130$&$-9.14$\\
10&500&0.9995093016&0.37045953&0.50580739&$-0.02310129$&$-30.58$\\
20&1000&0.9995526250&0.37042085&0.50578498&$-0.02310128$&$-61.22$\\\hline
\end{tabular}\end{table*}

\subsubsection{Displacement of the exceptional line}

Increasing the halo compactness shifts the coalescence of the
fundamental mode and the first overtone toward higher spin and
smaller scalar coupling on both sequences (Table~\ref{lineTable}).
Along $q_{\rm h}=30\C$, increasing $\C$ from $10^{-6}$ to
$3\times10^{-5}$ raises $\chi_{\ep}$ by $1.55\times10^{-4}$ and
lowers $\alpha_{\ep}$ by $1.66\times10^{-4}$. Both shifts are
well resolved. Over the same interval, the change in the common
damping rate is only $8\times10^{-7}$, comparable to the numerical
spread. The halo thus changes where the two modes merge while
leaving their common lifetime nearly unchanged.

The Kerr comparison predicts the direction of the displacement
but substantially underestimates the decrease in the critical
coupling. For $\C=10^{-5}$ and $q_{\rm h}=3\times10^{-4}$,
substituting the measured critical spin into
Eq.~(\ref{criticalcoupling}) gives $\alpha_{\ep}=0.370488$,
whereas radial matching gives $0.370441$. The Kerr prediction
accounts for only $17\%$ of the decrease from the vacuum value.
At the same compactness and $q_{\rm h}=5\times10^{-4}$, this
fraction rises to $21\%$.

The two filled points in Fig.~\ref{critical} show that even at
fixed compactness the displacement depends on how the matter is
distributed. The signed vertical offset from the Kerr curve is
$\dI/\sqrt{\chi_{\ep}}$. At $\C=10^{-5}$ we find
$\dI=-4.72\times10^{-5}$ for $q_{\rm h}=3\times10^{-4}$ and
$\dI=-3.06\times10^{-5}$ for $q_{\rm h}=5\times10^{-4}$.
The difference, $1.66\times10^{-5}$, exceeds the sum of the
variations under refinement, $6.4\times10^{-6}$ (Supplemental
Material, Sec.~S2). At $\C=10^{-6}$ the individual shifts are
comparable to the numerical spread.

The larger departure at $\C=10^{-5}$ occurs for the less massive
halo, which also has the smaller scale radius at fixed $\M$.
A common redshift rescales the complex separation of the two
modes and leaves its zero unchanged. Matching the horizon area
and angular momentum, however, leaves the exterior geometry
undetermined. 

\subsubsection{Higher overtones at fixed spin}
At $\chi=0.99999$ we search the $(\C,\alpha)$ plane along
$q_{\rm h}=30\C$ for exchanges between successive overtones.
In addition to the fundamental and first overtone, we find three
pairs that exchange under continuation around closed paths,
$(1,2)$, $(2,3)$, and $(3,4)$ (Table~\ref{higher}). The inferred
critical compactness and scalar coupling both decrease with
overtone number. Each point involves a different pair of modes.
Tracing an exceptional line requires following the same pair
as the spin varies.

The distinction between detecting an exchange and locating the
coalescence is especially important for the higher overtones.
A zero of $D$ can move within a contour under grid refinement
without changing the winding around that contour. For the
$(2,3)$ pair, the two finest background grids yield critical
couplings that differ by $3.5\times10^{-4}$. For the $(3,4)$
pair, the estimate shifts from $0.2703$ to $0.2724$ upon
refinement. We therefore regard all three higher pairs as
candidates for second-order exceptional points and restrict
the quantitative test of Eq.~(\ref{invariantprediction}) to
the fundamental mode and first overtone.

\begin{table*}[t]
\caption{Successive pairs at $\chi=0.99999$ and $q_{\rm h}=30\C$.
The middle columns show changes in the critical coupling with stationary
resolution. The compactness and the QNM frequency refer to the last available
fit in each row. Extra digits allow comparison between calculations.
The three higher pairs are candidates. A dash indicates that the
calculation was not repeated at that resolution.}
\label{higher}\par\smallskip\centering\small\begin{tabular}{ccccccc}\hline
Pair & Initial $\alpha$ & $\alpha$ ($176\times24$) & $\alpha$ ($182\times26$)&$10^6\C$&$\operatorname{Re}\Omega$&$\operatorname{Im}\Omega$\\\hline
$0,1$&0.369933&0.36993513&---&98.15958&0.50555721&$-0.02310396$\\
$1,2$&0.318721&0.31872647&0.31870446&18.86863&0.50372247&$-0.02062559$\\
$2,3$&0.289988&0.29004458&0.29039379&6.20868&0.50283154&$-0.01945129$\\
$3,4$&0.270273&0.27242892&0.27237701&2.52516&0.50232215&$-0.01876269$\\\hline
\end{tabular}\end{table*}

\section{Conclusions}\label{conclusions}

At fixed black hole mass, a dark matter halo can shift the spin
and scalar mass at which two resonances merge while leaving their
common lifetime almost unchanged.
We find this effect for the fundamental mode and first overtone of
the corotating massive scalar dipole. Along both halo sequences,
increasing the compactness moves the exceptional point to higher
spin and lower scalar coupling. Along $q_{\rm h}=30\C$, we resolve
both shifts even though the change in the common damping rate is
comparable to the numerical uncertainty.

The comparison with Kerr helps explain why a halo can lengthen
the lifetime of one mode and shorten that of another. The redshift
alone would lengthen both lifetimes as measured at infinity.
Matching the horizon area and angular momentum, however, selects
a Kerr black hole with a lower dimensionless spin and, for the
same scalar mass $\mu$, a larger scalar coupling. Near extremality, the damping
of some modes depends so strongly on spin that even a small reduction
in spin can offset the redshift. At $\chi=0.95$ and
$\alpha=0.35$ along $q_{\rm h}=30\C$, the fundamental lives longer
at $\C=0.1$ than at $\C=10^{-6}$, whereas the first overtone
decays more rapidly.

The location of the exceptional point tests how well this Kerr
description captures the difference between the two complex QNM
frequencies. A common redshift preserves their equality. Moreover,
changing the comparison mass at fixed $J$ and $\mu$ leaves
$\alpha\sqrt{\chi}=\mu\sqrt{J}$ unchanged. The Kerr prescription
therefore predicts that $\Iep$ retains its vacuum value along the
exceptional line. At $\C=10^{-5}$, inserting the calculated critical
spins into Eq.~(\ref{criticalcoupling}) accounts for only $17\%$
and $21\%$ of the decrease in the critical coupling for
$q_{\rm h}=3\times10^{-4}$ and $5\times10^{-4}$, respectively.
A Kerr fit that allows $J$ to vary could absorb part of this
discrepancy.

For the rotating spacetime with same compactness, the halo with the smaller scale radius
produces the larger shift in $\Iep$ [Fig.~\ref{critical}].
The Newtonian Hernquist potential offers a simple illustration of
why the halo scale can matter~\cite{Hernquist}. For $r\ll a_0$,
the leading term in $\Phi_{\rm h}=-M_{\rm halo}/(r+a_0)$ is
$-\C$, whereas the first correction is $\C r/a_0$. Halos with the
same central potential can therefore produce different gravitational
fields across the region sampled by the wave. In the relativistic
problem, the displacement alone cannot tell us how much of the
shift originates near the horizon and how much arises from
scattering farther out in the halo.

The two halos also lead to distinct predictions for a spin scan.
At $\C=10^{-5}$, the coupling $\alpha=0.370450$ lies above the
critical value for $q_{\rm h}=3\times10^{-4}$ and below it for
$q_{\rm h}=5\times10^{-4}$. As the spin varies, the local expansion
in Eq.~(\ref{unfold}) predicts a crossing of the damping rates
in the first halo and an avoided crossing in the second. A finely
spaced scan around each critical spin would test this prediction.

For the three higher-overtone pairs in Table~\ref{higher}, we find
that the modes exchange along closed paths in parameter space.
The exchange is insensitive to where the coalescence lies inside
the loop. Refining the background grid or changing the treatment
of the horizon still shifts the inferred locations of these
degeneracies. We therefore regard them as candidate exceptional
points.

How strongly the halo affects the ringdown depends on which
modes the initial perturbation excites.
Small perturbations can shift the poles of an open wave system
substantially~\cite{Nollert96,SpectralInstability,DestounisPS,SarkarPS}
while leaving the early waveform nearly
unchanged~\cite{NollertPrice,flea,stable}. Over one damping time
$\M/\gamma_{\ep}$, the relative phase accumulated by two nearby
modes is $|\operatorname{Re}(\Omega_A-\Omega_B)|/\gamma_{\ep}$.
As the modes merge, this phase tends to zero while the damping
time remains finite. The two tones thus become increasingly
difficult to resolve before they decay.

The combined response of the pair may nevertheless carry a
signature of the coalescence. At the exceptional point, the double
pole of the retarded Green function can give rise to a term
proportional to $t\,e^{-i\omega_{\ep}t}$. Its amplitude depends
on the source and can vanish for particular
perturbations~\cite{BertiExcite,moto,chords,ring,YBF}. Computing the scalar
response to a specified perturbation would determine whether this
term becomes appreciable during the ringdown. Extending this
analysis to gravitational waves would also require treating
perturbations of the matter supporting the halo.

\section*{Acknowledgments}
The work is funded by the National Natural Science Foundation of China with Grant No.~12405059, the Startup Fund for Advanced Talents of Nanchang University with Grant No. 28170256 and the Ganpo Talent Support Program with No. gpjc20260105. We used ChatGPT-6 family to assist with the literature review,
the implementation of numerical methods, the execution of numerical
calculations, the preparation of figures.

\appendix
\section{Wave calculation and benchmarks}\label{matching}

\subsection{Two formulations of the mode condition}\label{assembly}

In Kerr spacetime, the massive Klein--Gordon equation
separates~\cite{Teuk,TeukPress}, allowing QNM frequencies to be
computed by continued fractions~\cite{Leaver,PaniReview} or
isomonodromic methods~\cite{Isomono,RiemannHilbert,IsomonoQNMs}.
In the presence of the halo, angular harmonics with the same
azimuthal number and equatorial parity generally couple. A QNM
frequency is a value of $\Omega$ for which a nonzero solution
is ingoing at the horizon and has no incoming component in any
coupled angular channel at infinity.

We impose these boundary conditions in two ways on the same
numerical spacetime. In global collocation, the characteristic
function $F$ measures the source amplitude required to sustain
a normalized field. In radial matching, $F_{\rm m}$ measures the
remaining derivative mismatch between the inner and outer
solutions. In either formulation a zero gives a QNM frequency.
The search for exceptional points also requires that the scalar
reduction preserve the multiplicity of each zero.

\medskip
\noindent\textit{Global collocation.---}
We adapt the massless calculation of Ref.~\cite{DF} to a
massive field using spectral collocation~\cite{Jansen,LinQian,AnsorgMacedo,KerrHyper,Ripley}.
We interpolate $U$ in Eq.~(\ref{factored}) on $N+1$
Chebyshev--Gauss nodes $z\in(0,1)$ mapped to
$x=s_w z/[1+(s_w-1)z]$. The parameter $s_w>0$ controls the radial
spacing. For even equatorial parity, the angular nodes are the
$N_y$ positive roots of the Jacobi polynomial
$P_{2N_y}^{(|m|,|m|)}(y)$, where $y=\cos\theta$.

We differentiate the interpolant of $U$ numerically and the
phase factors analytically. Near the massless limit, the following
identities derived from Eq.~(\ref{outmom}) avoid subtracting nearly
equal quantities when computing the phase corrections,
\begin{align}
 k-\omega&=-\frac{\mu^2}{k+\omega},\nonumber\\
 \beta-2M_{\rm ADM}\omega
 &=M_{\rm ADM}\frac{(k-\omega)^2}{k}.
 \label{phasecorrection}
\end{align}

We augment the homogeneous system in Eq.~(\ref{waveproblem})
with a source of fixed profile $b$ and solve simultaneously for
the nodal values $u$ and the source amplitude $F$,
\begin{equation}
 \underbrace{\begin{pmatrix}L&b\\ c^\dagger&0\end{pmatrix}}_{\mathcal A}
 \binom{u}{F}=\binom{0}{1}.
 \label{border}
\end{equation}
The last row fixes the normalization $c^\dagger u=1$. The first
gives $Lu=-bF$, so the field satisfies the homogeneous wave
equation precisely when $F=0$.

For a one-dimensional kernel of $L$, we choose fixed vectors
$b$ and $c$ with nonzero overlaps with the left and right null
vectors, respectively. Then $\mathcal A$ remains invertible near
the root, and $F=\det L/\det\mathcal A$ has the same order of
vanishing as $\det L$.
Differentiating Eq.~(\ref{border}) at fixed $p$ gives
\begin{equation*}
 \mathcal A\binom{\partial_\Omega u}{\partial_\Omega F}
 =-\binom{(\partial_\Omega L)u}{0},
\end{equation*}
so we can reuse the factorization of $\mathcal A$ to impose the
double-root conditions $F=\partial_\Omega F=0$ in
Eq.~(\ref{double}).

\medskip
\noindent\textit{Radial matching.---}
For $\ell=m=1$, we remove the factor $\sin\theta$ and project
the field onto $P_{2j}^{(1,1)}(y)$, $0\leq j<N_y$. In the
coordinate $q=(r-r_H)/(r+r_H)$, we construct $N_y$ independent
ingoing series with leading factor
$q^{-i(\omega-m\Omega_H)/\kappa}$. The columns of $X_{\rm in}$
represent these solutions, with one row per angular channel.

For each column we solve the outgoing exterior problem with the
same field values at $q_0=0.55$. Thus
$X_{\rm out}(q_0)=X_{\rm in}(q_0)$ by construction. With the
radial factors restored, the derivative jumps form the matrix
\begin{equation}
 \mathsf B=\left.q\partial_q
 (X_{\rm in}-X_{\rm out})\right|_{q_0}.
 \label{jump}
\end{equation}
A nonzero vector in the null space of $\mathsf B$ selects a combination
whose radial derivatives agree in all channels. Separating the
dipole channel $j=0$ from the higher channels $h$, we eliminate
the latter whenever $B_{hh}$ is invertible. The remaining scalar
condition is
\begin{equation*}
 F_{\rm m}=B_{00}-B_{0h}B_{hh}^{-1}B_{h0}=0.
\end{equation*}
Since $\det\mathsf B=(\det B_{hh})F_{\rm m}$, this reduction
also preserves multiplicity. We solve Eq.~(\ref{double}) with
$F_{\rm m}$ in place of $F$. At a double zero we check that
$\mathsf B$ has rank $N_y-1$, so the two resonances share a
single independent mode function. Local analyticity on the
outgoing sheet allows us to evaluate $\partial_\Omega F_{\rm m}$ along
$\operatorname{Re}\Omega$ using a five-point stencil with a
final step of $3\times10^{-6}$.

For the convergence test we increase the numbers of exterior
Legendre--Radau points, angular functions, and horizon series
terms from $(102,4,160)$ to $(128,5,210)$. In the wider survey
we also rotate the exterior radial path into the complex plane
to suppress the outgoing exponential. In the massless benchmark
(Table~\ref{tab:external}) we vary both the rotation angle and
the method of continuing the metric to complex radii.

\begin{table*}[t]
\caption{Massless scalar QNM frequencies $\Omega=\M\omega$ for
$\ell=m=2$, $q_{\rm h}=10$, and $\C=0.1$. The third column
reproduces Table~I of Ref.~\cite{DF}. We compute the absolute
difference $d=|\Omega_{\rm num}-\Omega_{\rm DF}|$ using our
unrounded result and the published five-decimal values.
The spread $s$ is the largest absolute change from our reference
result among the numerical variants that converged on the same
background. For $n=0,1$, the differences are below
$1.5\times10^{-5}$ at both spins. For $n=2$, both $d$ and $s$
are of order $10^{-2}$, and we mark the unresolved results
with a dagger. The extra digits facilitate comparison.}
\label{tab:external}
\par\smallskip\centering\small
\begin{tabular}{ccrrrr}\hline
$\chi$ & $n$ & $\Omega_{\rm DF}$ & $\Omega_{\rm num}$ & $d$ & $s$ \\
\hline
0.402 & 0 & $0.45006-0.07895i$ & $0.4500629-0.0789457i$ & $5.22\!\times\!10^{-6}$ & $9.79\!\times\!10^{-9}$ \\
0.402 & 1 & $0.43732-0.23998i$ & $0.4373157-0.2399830i$ & $5.24\!\times\!10^{-6}$ & $2.48\!\times\!10^{-5}$ \\
0.402 & $2^{\dagger}$ & $0.41536-0.40932i$ & $0.4251113-0.4043157i$ & $1.10\!\times\!10^{-2}$ & $1.27\!\times\!10^{-2}$ \\[3pt]
0.900 & 0 & $0.55157-0.07013i$ & $0.5515743-0.0701274i$ & $5.02\!\times\!10^{-6}$ & $4.01\!\times\!10^{-7}$ \\
0.900 & 1 & $0.54512-0.21150i$ & $0.5451231-0.2115140i$ & $1.43\!\times\!10^{-5}$ & $1.12\!\times\!10^{-5}$ \\
0.900 & $2^{\dagger}$ & $0.53341-0.35590i$ & $0.5289519-0.3462275i$ & $1.07\!\times\!10^{-2}$ & $1.10\!\times\!10^{-2}$ \\\hline
\end{tabular}

\end{table*}

\noindent\textit{Vacuum reference.---}
To resolve the displacement of the exceptional point in a dilute
halo, we first establish the accuracy of the critical coupling
$\alpha_{\vac}$ in Kerr. At each trial QNM frequency, we recompute
the spheroidal eigenvalue in a basis of spherical harmonics with
the same $m$ and equatorial parity~\cite{Spheroidal,CookZ,BertiCode}.
We locate the coalescence of the fundamental dipole and its first
overtone by finding a double zero of the radial continued fraction
on the outgoing sheet~\cite{Leaver,Dolan}.

As we increase the depth of the continued fraction from 340 to 900
and then to 1800, we retain 6, 8, and 12 angular harmonics,
respectively. The corresponding values of $\alpha_{\vac}$ are
$0.370504922$, $0.370498133$, and $0.370498139$. The first and
last estimates differ by $6.8\times10^{-6}$. For comparison,
the halo with $\C=10^{-6}$ and $q_{\rm h}=3\times10^{-5}$ shifts
the critical coupling by about $5.7\times10^{-6}$ relative to
Kerr. The coarsest truncation would therefore introduce an error
as large as the effect we seek to measure. Increasing the depth
from 1800 to 5600 and the number of harmonics from 12 to 14
changes $\alpha_{\vac}$ by less than $1.4\times10^{-11}$.
We use the finest calculation for the Kerr reference in
Eq.~(\ref{vacuumep}).

\medskip
\noindent\textit{Isolated mode in a halo.---}
For the fundamental $\ell=m=1$ mode in Table~\ref{tab:poles},
we test the resolution of the spacetime and of the scalar field
separately. We fix $\chi=0.98$, $\alpha=0.35$, $\C=10^{-2}$,
and $q_{\rm h}=0.3$. With $138\times22$ spectral coefficients
per background field and a wave grid specified by
$(N,N_y,s_w)=(82,5,7)$, we obtain
\begin{equation*}
 \Omega_0=0.47190012945-0.05298280859i .
\end{equation*}
We quote extra digits to show the changes under refinement.

With the background held fixed, changing the wave grid to
$(70,4,6)$ shifts the QNM frequency by
$|\delta\Omega_0|=3.9\times10^{-11}$. Keeping the original
wave grid and reducing the background resolution to $106\times18$
gives $|\delta\Omega_0|=2.4\times10^{-10}$. For this mode, the
change in background resolution thus has the larger effect.
The residual of the row-scaled system,
$\|Lu\|_\infty<10^{-15}$ for $\|u\|_\infty=1$, measures how
accurately we solve the discrete equations on a given grid.
It does not bound the error in the continuum QNM frequency.

\subsection{Massless quadrupole in a halo}\label{massbench}

\noindent\textit{Comparison with published QNM frequencies.---}
We first test whether our massive scalar solver recovers the
massless spectrum computed in Ref.~\cite{DF}. For this comparison
we set $\alpha=0$ and consider the corotating quadrupole
($\ell=m=2$) in a halo with $q_{\rm h}=10$ and $\C=0.1$.
This halo lies outside the two sequences used for the massive
dipole. At our finest background resolution of $80\times8$, we
obtain $\M\kappa=0.20063$ for $\chi=0.402$ and $0.16499$ for
$\chi=0.900$.

The reference wave calculation uses 133 radial nodes and six
angular functions. We rotate the exterior radial path by
$65^\circ$ into the complex plane so that the outgoing wave
decays along the path. To assess the sensitivity of the QNM
frequencies to this procedure, we vary the resolution, the
radius at which the path bends, and the rotation angle. We also
compare two ways of evaluating the metric at complex radii.
One uses the spectral expansion directly. The other uses a
rational approximation fitted to the metric on the real axis.

At both spins, the fundamental and first-overtone QNM frequencies
agree with Table~I of Ref.~\cite{DF} to within $1.5\times10^{-5}$
(Table~\ref{tab:external}). For the fundamental at $\chi=0.900$,
Table~VII of Ref.~\cite{DF} gives the more precise value
$\Omega_0=0.551574289-0.070127395i$. Our unrounded result differs
by $1.7\times10^{-9}$, less than the spread of $4.0\times10^{-7}$
among our numerical calculations.

The agreement deteriorates for the second overtone. At both spins,
the discrepancy with Ref.~\cite{DF} and the spread among our
calculations are of order $10^{-2}$. At $\chi=0.900$, three of
the four numerical variants reach the target halo for the first
overtone, but only two do so for the second. We therefore regard
the second overtone as unresolved at both spins.

\medskip
\noindent\textit{Small-mass limit.---}
The comparison at $\alpha=0$ cannot test how the scalar mass
enters the wave equation or the outgoing boundary condition. We therefore follow the fundamental mode
as we increase $\alpha$ at fixed geometry. Away from the
propagation threshold, the wave operator and the outgoing
boundary condition are analytic in $\mu^2$. For a simple QNM
frequency, the leading shift is consequently quadratic in
$\alpha$,
\begin{equation*}
 \Delta\Omega_0(\alpha)\equiv\Omega_0(\alpha)-\Omega_0(0)
 =c_2\alpha^2+O(\alpha^4),
\end{equation*}
where $c_2$ is complex. At $\chi=0.900$, we obtain
\begin{align*}
 \Delta\Omega_0(0.005)&=(3.784+0.872i)\times10^{-6},\\
 \Delta\Omega_0(0.010)&=(15.135+3.488i)\times10^{-6}.
\end{align*}
Doubling the scalar mass increases both components of the shift
by a factor of approximately four, as expected. The real part of the QNM frequency
increases, while its imaginary part becomes less negative. The
mode thus oscillates slightly faster and decays more slowly than
in the massless limit.

\section{Numerical resolution and tests of mode coalescence}
\label{accuracy}

Two QNM frequencies can exchange around a closed path even if
numerical refinement moves the exceptional point within the path.
We therefore test the coalescence of the modes and the accuracy
of its location separately.

\subsection{Search for mode exchange in the survey}\label{windtest}

Along $q_{\rm h}=30\C$, we sample 15 spins in $[0.01,0.99]$,
23 scalar couplings in $[10^{-4},0.8]$, and 13 halo compactnesses
in $[10^{-6},0.1]$. For the five dipole branches $n=0,\ldots,4$,
we obtain $21\,352$ damped modes out of $22\,425$ possible
entries. In the remaining $1\,073$ cases we could not continue
the fundamental mode reliably. These gaps leave the stability of
that branch undetermined at the corresponding parameters.

For each of the ten mode pairs, we evaluate the winding of
$D=(\Omega_A-\Omega_B)^2$ around grid faces in all three
coordinate planes. A small numerical error in either root can
produce a large phase error when the roots are close. We
therefore require both QNM frequencies at all four corners and
a separation at each corner greater than ten times the sum of
their individual numerical variations.

Of the $118\,280$ combinations of a mode pair and a cell face,
$106\,068$ meet these criteria. With the corners numbered
consecutively around each face, we approximate Eq.~(\ref{winding}) by
\begin{equation*}
 w_{\rm grid}=\frac{1}{2\pi}\sum_{j=1}^{4}
 \operatorname{Arg}\!\left(\frac{D_{j+1}}{D_j}\right),
 \qquad D_5=D_1 ,
\end{equation*}
where $\operatorname{Arg}$ denotes the principal argument.
Every accepted face gives zero winding. The largest measured
phase increment is below $8.58^\circ$. We impose no cutoff on
this increment. Sampling only the corners can miss a rapid phase
variation along an edge, and two enclosed zeros with opposite
windings can cancel. The survey therefore leaves open the
possibility of additional exceptional points at $\chi\leq0.99$.

\subsection{Accuracy of the stationary spacetime}

Global collocation and radial matching share the same background,
so agreement between them cannot reveal errors common to the
two calculations. For twelve equilibria near the lowest
exceptional line, refinement from $110\times18$ to $155\times23$
radial and angular coefficients changes $A_H/\M^2$ by less than
$2.09\times10^{-8}$. On a common $101\times11$ grid, the maximum
change in each metric potential is below $3.91\times10^{-8}$
times its peak absolute value on the coarser grid.

We also evaluate the Einstein equations between collocation
points in the orthonormal fluid frame. We define the local
residual as
\begin{equation*}
 E_G=\max_{\hat a,\hat b}
 \left|G_{\hat a\hat b}-8\pi T_{\hat a\hat b}\right|.
\end{equation*}
On the $182\times26$ backgrounds we sample seven polar angles
at each of 25 radii from $1.35r_H$ to $250\M$. The quantity $\M^2E_G$ measures the
absolute mismatch in curvature units, while $E_G/(8\pi\rho)$
compares it with the local matter source.

For the lowest pair at $\C=10^{-5}$, the density-normalized
residual peaks at the innermost sampled radius, $1.35r_H$.
It reaches $1.81$ for $q_{\rm h}=30\C$ and $1.45$ for
$q_{\rm h}=50\C$. For the initial $(3,4)$ candidate,
$\M^2E_G$ never exceeds $5.85\times10^{-7}$ on the sample,
yet $E_G/(8\pi\rho)$ reaches $180$ at $250\M$, where the
density is very low. Thus a well-converged horizon area can
coexist with large local residuals relative to the matter
source. To assess their effect on the spectrum, we repeat
the wave calculation on refined backgrounds.

\subsection{The lowest exceptional line}\label{localEP}

\noindent\textit{Multiplicity of the resonance.---}
Consider the fundamental mode and first overtone at
$\C=10^{-5}$ and $q_{\rm h}=3\times10^{-4}$. We interpolate
the wave matrix quadratically in spin using three neighboring
backgrounds. On the grid $(N,N_y,s_w)=(104,4,45)$, the
double-root conditions in Eq.~(\ref{double}) give
\begin{equation*}
 \chi_{\ep}=0.9995193554,\qquad
 \alpha_{\ep}=0.37044189 .
\end{equation*}
We first hold the physical parameters fixed and draw a circle of
radius $4.8\times10^{-4}$ around the computed $\Omega_{\ep}$ in
the complex QNM frequency plane. With either 24 or 48 intervals,
the phase of $\det L$ advances by $4\pi$. By the argument
principle, the circle encloses two zeros counted with
multiplicity~\cite{Beyn}.

This count also admits two distinct simple zeros. To resolve
the ambiguity, we verify that $F_{\Omega\Omega}\ne0$ at the
double root and determine the dimension of the null space.
The two smallest singular values of the scaled matrix $L$
are $4.4\times10^{-17}$ and $3.4\times10^{-7}$. Only the
smaller is consistent with zero. We also find a generalized
eigenvector $u_1$ satisfying $Lu_1=-(\partial_\Omega L)u$
with a normalized residual of $1.6\times10^{-12}$. The
evidence thus supports a double root with only one independent
mode function, as required for a second-order exceptional point.

\begin{table*}[t]
\caption{Global collocation results for the lowest dipole pair.
The two groups correspond to $q_{\rm h}=30\C$ and $50\C$.
See Table~\ref{lineTable} for radial matching. The last column
gives the positive damping rate. Parentheses give variations in
the last digits, rounded up, e.g., $0.3704419(31)$ denotes a
variation of $3.1\times10^{-6}$. Tests vary by row and include
resolution, radial mapping, spin interpolation, horizon treatment,
and exterior rotation. Rows without parentheses have only
wave-grid tests.}
\label{global}
\par\smallskip\centering\small
\begin{tabular}{cccccc}\hline
$10^6\C$ & $10^6q_{\rm h}$ & $\chi_{\ep}$ & $\alpha_{\ep}$
& $\operatorname{Re}\Omega_{\ep}$ & $-\operatorname{Im}\Omega_{\ep}$\\
\hline
1  & 30  & $0.999471317(25)$ & $0.3704925(24)$ & $0.50582703(57)$ & $0.02310133(35)$\\
3  & 90  & $0.999481992(6)$  & $0.3704812(11)$ & $0.50582149(10)$ & $0.02310141(13)$\\
10 & 300 & $0.999519355(14)$ & $0.3704419(31)$ & $0.50580209(25)$ & $0.02310168(28)$\\
30 & 900 & $0.999626108(36)$ & $0.3703300(95)$ & $0.50574672(61)$ & $0.02310252(81)$\\
\hline
1  & 50   & $0.999470312(25)$ & $0.3704942(25)$ & $0.50582757(57)$ & $0.02310129(36)$\\
3  & 150  & $0.999478976$     & $0.3704865$     & $0.50582309$     & $0.02310129$\\
10 & 500  & $0.999509302(29)$ & $0.3704594(33)$ & $0.50580739(63)$ & $0.02310128(45)$\\
20 & 1000 & $0.999552625$     & $0.3704207$     & $0.50578498$     & $0.02310127$\\\hline
\end{tabular}

\end{table*}

\medskip
\noindent\textit{Exchange in parameter space.---}
The contour above counts roots at fixed physical parameters.
The loop in Fig.~\ref{line} instead follows the two roots as
$(\chi,\alpha)$ vary at fixed halo parameters. For each entry
in Table~\ref{global}, we sample an ellipse in 24 intervals.
We choose its semiaxes so that
$|D_\chi|\Delta\chi=|D_\alpha|\Delta\alpha$, giving the spin
and coupling equal weight in the linear variation of $D$.
On each ellipse, $D$ winds once around the origin and the roots
exchange. The largest phase step is below $0.63$ rad.
At $\C=10^{-5}$ the exchange persists on both sequences when
we halve the semiaxes.

To check the effect of interpolation in spin at this compactness,
we recompute the backgrounds at resolution $182\times26$ along
rectangular paths with half-widths $6\times10^{-7}$ in $\chi$
and $1.7\times10^{-4}$ in $\alpha$. With 12 intervals per
circuit, the largest phase step is below $1.20$ rad and the
sampled gap $|\Omega_A-\Omega_B|$ stays above $4.0\times10^{-4}$.
The roots exchange after one circuit and return to their initial
QNM frequencies after two.

\medskip
\noindent\textit{Location of the coalescence.---}
For the three backgrounds used in the double-root test,
changing the wave grid from $(104,4,45)$ to $(90,3,36)$ or
$(116,4,58)$ shifts $\Omega_{\ep}$ by $3.7\times10^{-9}$
or $9.5\times10^{-9}$ in magnitude, respectively. Radial
matching shifts it by $1.1\times10^{-7}$. Across the eight
halos, the two methods agree to within $1.12\times10^{-8}$
in $\chi_{\ep}$, $3.44\times10^{-6}$ in $\alpha_{\ep}$,
and $4.38\times10^{-7}$ in $\Omega_{\ep}$.

For the Kerr comparison we propagate the variations in
Table~\ref{global} to $\Iep=\alpha_{\ep}\sqrt{\chi_{\ep}}$.
Adding the magnitudes of the two first-order contributions gives
\begin{equation*}
 s_{\mathcal I}=\sqrt{\chi_{\ep}}\,s_\alpha+
 \frac{\alpha_{\ep}}{2\sqrt{\chi_{\ep}}}\,s_\chi ,
\end{equation*}
where $s_\alpha$ and $s_\chi$ are the variations in the same
row. At $\C=10^{-5}$ we obtain $s_{\mathcal I}\simeq
3.1\times10^{-6}$ and $3.3\times10^{-6}$ for $q_{\rm h}=30\C$
and $50\C$, respectively. Switching from collocation to matching
changes $\Iep$ by $8.4\times10^{-7}$ and $1.0\times10^{-7}$
in magnitude. These spreads measure sensitivity to the numerical
choices we tested. They carry no statistical confidence level.

\subsection{Higher overtones at fixed spin}

At $\chi=0.99999$ we vary $(\C,\alpha)$ along $q_{\rm h}=30\C$.
For each adjacent pair in Table~\ref{higher}, we
construct backgrounds at three nearby compactnesses and retain
only fitted zeros within the sampled interval. On the
$176\times24$ backgrounds, the fitted $\alpha_{\ep}$ varies by
$2.5\times10^{-7}$, $1.7\times10^{-5}$, $9.3\times10^{-5}$,
and $8.8\times10^{-4}$ for $(0,1)$ through $(3,4)$, respectively,
as we vary the wave grid and near-horizon expansion.
For $(2,3)$, refining the background to $182\times26$
shifts the fitted coupling by $3.5\times10^{-4}$, nearly four
times the range obtained by varying the wave calculation alone.

On the finer backgrounds we follow the $(1,2)$, $(2,3)$, and
$(3,4)$ pairs twice around separate rectangles in $(\C,\alpha)$. For the chosen
orientation, $D$ has winding $-1$ per circuit. The largest phase
step is $1.41$ rad and the smallest sampled separation exceeds
$3.6\times10^{-4}$. In all three cases the modes exchange after one
circuit and return to their initial assignment after two.
The exchange persists under refinement, whereas the locations
of the enclosed degeneracies remain uncertain. We therefore
treat all three as candidate exceptional points.


\small\begin{thebibliography}{102}
\bibitem{Vish} C.V. Vishveshwara, \href{https://doi.org/10.1038/227936a0}{Scattering of Gravitational Radiation by a Schwarzschild Black-hole}, Nature \textbf{227}, 936 (1970).
\bibitem{Press} W. H. Press, \href{https://doi.org/10.1086/180849}{Long Wave Trains of Gravitational Waves from a Vibrating Black Hole}, Astrophys. J. Lett. \textbf{170}, L105 (1971).
\bibitem{KS} K. D. Kokkotas and B. G. Schmidt, \href{https://doi.org/10.12942/lrr-1999-2}{Quasinormal modes of stars and black holes}, Living Rev. Relativ. \textbf{2}, 2 (1999).
\bibitem{Nollert} H.-P. Nollert, \href{https://doi.org/10.1088/0264-9381/16/12/201}{Quasinormal modes: the characteristic `sound' of black holes and neutron stars}, Class. Quantum Grav. \textbf{16}, R159 (1999).
\bibitem{BCS} E. Berti, V. Cardoso, and A. O. Starinets, \href{https://doi.org/10.1088/0264-9381/26/16/163001}{Quasinormal modes of black holes and black branes}, Class. Quantum Grav. \textbf{26}, 163001 (2009).
\bibitem{KZreview} R.A. Konoplya and A. Zhidenko, \href{https://doi.org/10.1103/RevModPhys.83.793}{Quasinormal modes of black holes: From astrophysics to string theory}, Rev. Mod. Phys. \textbf{83}, 793 (2011).
\bibitem{Detweiler} S. L. Detweiler, \href{https://doi.org/10.1086/158109}{Black holes and gravitational waves. III. The resonant frequencies of rotating holes}, Astrophys. J. \textbf{239}, 292 (1980).
\bibitem{Dreyer} O. Dreyer, B. J. Kelly, B. Krishnan, L. S. Finn, D. Garrison, and R. Lopez-Aleman, \href{https://doi.org/10.1088/0264-9381/21/4/003}{Black hole spectroscopy: Testing general relativity through gravitational wave observations}, Class. Quantum Grav. \textbf{21}, 787 (2004).
\bibitem{BertiSpectro} E. Berti, V. Cardoso, and C. M. Will, \href{https://doi.org/10.1103/PhysRevD.73.064030}{On gravitational-wave spectroscopy of massive black holes with the space interferometer LISA}, Phys. Rev. D \textbf{73}, 064030 (2006).
\bibitem{BertiTest} E. Berti, K. Yagi, H. Yang, and N. Yunes, \href{https://doi.org/10.1007/s10714-018-2372-6}{Extreme Gravity Tests with Gravitational Waves from Compact Binary Coalescences: (II) Ringdown}, Gen. Relativ. Gravit. \textbf{50}, 49 (2018).
\bibitem{GW150914} B.P. Abbott, \textit{et al.}, \href{https://doi.org/10.1103/PhysRevLett.116.061102}{Observation of Gravitational Waves from a Binary Black Hole Merger}, Phys. Rev. Lett. \textbf{116}, 061102 (2016).
\bibitem{GW150914tests} B.P. Abbott, \textit{et al.}, \href{https://doi.org/10.1103/PhysRevLett.116.221101}{Tests of general relativity with GW150914}, Phys. Rev. Lett. \textbf{116}, 221101 (2016).
\bibitem{London} L. London, D. Shoemaker, and J. Healy, \href{https://doi.org/10.1103/PhysRevD.90.124032}{Modeling ringdown: Beyond the fundamental quasinormal modes}, Phys. Rev. D \textbf{90}, 124032 (2014).
\bibitem{Giesler} M. Giesler, M. Isi, M. A. Scheel, and S. Teukolsky, \href{https://doi.org/10.1103/PhysRevX.9.041060}{Black Hole Ringdown: The Importance of Overtones}, Phys. Rev. X \textbf{9}, 041060 (2019).
\bibitem{Isi} M. Isi, M. Giesler, W. M. Farr, M. A. Scheel, and S. A. Teukolsky, \href{https://doi.org/10.1103/PhysRevLett.123.111102}{Testing the no-hair theorem with GW150914}, Phys. Rev. Lett. \textbf{123}, 111102 (2019).
\bibitem{Baibhav} V. Baibhav, \textit{et al.}, \href{https://doi.org/10.1103/PhysRevD.108.104020}{Agnostic black hole spectroscopy: Quasinormal mode content of numerical relativity waveforms and limits of validity of linear perturbation theory}, Phys. Rev. D \textbf{108}, 104020 (2023).
\bibitem{VisserDirty} M. Visser, \href{https://doi.org/10.1103/PhysRevD.46.2445}{Dirty black holes: Thermodynamics and horizon structure}, Phys. Rev. D \textbf{46}, 2445 (1992).
\bibitem{LeungDirty} P.T. Leung, Y.T. Liu, W.M. Suen, C.Y. Tam, and K. Young, \href{https://doi.org/10.1103/PhysRevLett.78.2894}{Quasinormal modes of dirty black holes}, Phys. Rev. Lett. \textbf{78}, 2894 (1997).
\bibitem{LeungPert} P.T. Leung, Y.T. Liu, W.M. Suen, C.Y. Tam, and K. Young, \href{https://doi.org/10.1103/PhysRevD.59.044034}{Perturbative approach to the quasinormal modes of dirty black holes}, Phys. Rev. D \textbf{59}, 044034 (1999).
\bibitem{BCP} E. Barausse, V. Cardoso, and P. Pani, \href{https://doi.org/10.1103/PhysRevD.89.104059}{Can environmental effects spoil precision gravitational-wave astrophysics?}, Phys. Rev. D \textbf{89}, 104059 (2014).
\bibitem{CardosoMaselli} V. Cardoso and A. Maselli, \href{https://doi.org/10.1051/0004-6361/202037654}{Constraints on the astrophysical environment of binaries with gravitational-wave observations}, Astron. Astrophys. \textbf{644}, A147 (2020).
\bibitem{Hernquist} L. Hernquist, \href{https://doi.org/10.1086/168845}{An Analytical Model for Spherical Galaxies and Bulges}, Astrophys. J. \textbf{356}, 359 (1990).
\bibitem{NFW} J. F. Navarro, C. S. Frenk, and S. D.M. White, \href{https://doi.org/10.1086/304888}{A Universal density profile from hierarchical clustering}, Astrophys. J. \textbf{490}, 493 (1997).
\bibitem{Gondolo} P. Gondolo and J. Silk, \href{https://doi.org/10.1103/PhysRevLett.83.1719}{Dark matter annihilation at the galactic center}, Phys. Rev. Lett. \textbf{83}, 1719 (1999).
\bibitem{Sadeghian} L. Sadeghian, F. Ferrer, and C. M. Will, \href{https://doi.org/10.1103/PhysRevD.88.063522}{Dark matter distributions around massive black holes: A general relativistic analysis}, Phys. Rev. D \textbf{88}, 063522 (2013).
\bibitem{Ferrer} F. Ferrer, A. M. da Rosa, and C. M. Will, \href{https://doi.org/10.1103/PhysRevD.96.083014}{Dark matter spikes in the vicinity of Kerr black holes}, Phys. Rev. D \textbf{96}, 083014 (2017).
\bibitem{Speeney} N. Speeney, A. Antonelli, V. Baibhav, and E. Berti, \href{https://doi.org/10.1103/PhysRevD.106.044027}{Impact of relativistic corrections on the detectability of dark-matter spikes with gravitational waves}, Phys. Rev. D \textbf{106}, 044027 (2022).
\bibitem{galaxy} V. Cardoso, K. Destounis, F. Duque, R. P. Macedo, and A. Maselli, \href{https://doi.org/10.1103/PhysRevD.105.L061501}{Black holes in galaxies: Environmental impact on gravitational-wave generation and propagation}, Phys. Rev. D \textbf{105}, L061501 (2022).
\bibitem{KonoplyaHalo} R.A. Konoplya, \href{https://doi.org/10.1016/j.physletb.2021.136734}{Black holes in galactic centers: Quasinormal ringing, grey-body factors and Unruh temperature}, Phys. Lett. B \textbf{823}, 136734 (2021).
\bibitem{DuqueHalo} V. Cardoso, K. Destounis, F. Duque, R. Panosso Macedo, and A. Maselli, \href{https://doi.org/10.1103/PhysRevLett.129.241103}{Gravitational Waves from Extreme-Mass-Ratio Systems in Astrophysical Environments}, Phys. Rev. Lett. \textbf{129}, 241103 (2022).
\bibitem{Pezzella} L. Pezzella, K. Destounis, A. Maselli, and V. Cardoso, \href{https://doi.org/10.1103/PhysRevD.111.064026}{Quasinormal modes of black holes embedded in halos of matter}, Phys. Rev. D \textbf{111}, 064026 (2025).
\bibitem{FC} P.\,G.\,S. Fernandes and V. Cardoso, \href{https://doi.org/10.1103/9shv-5d21}{Spinning Black Holes in Astrophysical Environments}, Phys. Rev. Lett. \textbf{135}, 211403 (2025).
\bibitem{DF} K. Destounis and P.\,G.\,S. Fernandes, \href{https://arxiv.org/abs/2612.00136}{Ringdown of rotating black holes in dark matter halos: Spin dependence and redshift}, arXiv:2612.00136 (2026).
\bibitem{LuiChung} L. Lui and A. K.-W. Chung, \href{https://arxiv.org/abs/2612.10179}{Quasinormal modes of rotating black holes in astrophysical dark-matter halos}, arXiv:2612.10179 (2026).
\bibitem{SimoneWill} L. E. Simone and C. M. Will, \href{https://doi.org/10.1088/0264-9381/9/4/012}{Massive scalar quasinormal modes of Schwarzschild and Kerr black holes}, Class. Quantum Grav. \textbf{9}, 963 (1992).
\bibitem{Ohashi} A. Ohashi and M.-a. Sakagami, \href{https://doi.org/10.1088/0264-9381/21/16/010}{Massive quasi-normal mode}, Class. Quantum Grav. \textbf{21}, 3973 (2004).
\bibitem{KonoplyaMass} R.A. Konoplya and A.V. Zhidenko, \href{https://doi.org/10.1016/j.physletb.2005.01.078}{Decay of massive scalar field in a Schwarzschild background}, Phys. Lett. B \textbf{609}, 377 (2005).
\bibitem{KZmass} R.A. Konoplya and A. Zhidenko, \href{https://doi.org/10.1103/PhysRevD.73.124040}{Stability and quasinormal modes of the massive scalar field around Kerr black holes}, Phys. Rev. D \textbf{73}, 124040 (2006).
\bibitem{HuiDM} L. Hui, \href{https://doi.org/10.1146/annurev-astro-120920-010024}{Wave Dark Matter}, Annu. Rev. Astron. Astrophys. \textbf{59}, 247 (2021).
\bibitem{YangBif} H. Yang, F. Zhang, A. Zimmerman, D. A. Nichols, E. Berti, and Y. Chen, \href{https://doi.org/10.1103/PhysRevD.87.041502}{Branching of quasinormal modes for nearly extremal Kerr black holes}, Phys. Rev. D \textbf{87}, 041502 (2013).
\bibitem{YangNear} H. Yang, A. Zimmerman, A. Zenginoglu, F. Zhang, E. Berti, and Y. Chen, \href{https://doi.org/10.1103/PhysRevD.88.044047}{Quasinormal modes of nearly extremal Kerr spacetimes: spectrum bifurcation and power-law ringdown}, Phys. Rev. D \textbf{88}, 044047 (2013).
\bibitem{RichartzExtreme} M. Richartz, \href{https://doi.org/10.1103/PhysRevD.93.064062}{Quasinormal modes of extremal black holes}, Phys. Rev. D \textbf{93}, 064062 (2016).
\bibitem{CasalsLong} S. E. Gralla, A. Zimmerman, and P. Zimmerman, \href{https://doi.org/10.1103/PhysRevD.94.084017}{Transient Instability of Rapidly Rotating Black Holes}, Phys. Rev. D \textbf{94}, 084017 (2016).
\bibitem{Kerr} J. P. Cavalcante, M. Richartz, and B. C. da Cunha, \href{https://doi.org/10.1103/PhysRevLett.133.261401}{Exceptional Point and Hysteresis in Perturbations of Kerr Black Holes}, Phys. Rev. Lett. \textbf{133}, 261401 (2024).
\bibitem{details} J. P. Cavalcante, M. Richartz, and B. C. da Cunha, \href{https://doi.org/10.1103/PhysRevD.110.124064}{Massive scalar perturbations in Kerr black holes: Near extremal analysis}, Phys. Rev. D \textbf{110}, 124064 (2024).
\bibitem{cascade} J. P. Cavalcante, M. Richartz, and B. C. da Cunha, \href{https://doi.org/10.1103/mssm-ws7d}{Ergodic hysteresis of the Kerr black hole spectrum}, Phys. Rev. D \textbf{113}, L101504 (2026).
\bibitem{YBF} Y. Yang, E. Berti, and N. Franchini, \href{https://doi.org/10.1103/hfv8-n444}{Black Hole Quasinormal Mode Resonances}, Phys. Rev. Lett. \textbf{135}, 201401 (2025).
\bibitem{KN} J. P. Cavalcante and M. Richartz, \href{https://arxiv.org/abs/2607.09878}{Exceptional lines in the Kerr-Newman black hole spectrum}, arXiv:2607.09878 (2026).
\bibitem{nariai} N. Nakamoto and N. Oshita, \href{https://doi.org/10.1103/q6q5-lmwt}{Exceptional lines and excitation of nearly double-pole quasinormal modes: A semianalytic study in the Nariai black hole}, Phys. Rev. D \textbf{113}, 104032 (2026).
\bibitem{local} M. Ould El Hadj and S. R. Dolan, \href{https://arxiv.org/abs/2608.16283}{Exceptional points of the Schwarzschild spectrum under local potential perturbation: The Princess and the Pea}, arXiv:2608.16283 (2026).
\bibitem{Zouros} T.J.M. Zouros and D.M. Eardley, \href{https://doi.org/10.1016/0003-4916(79)90237-9}{Instabilities of massive scalar perturbations of a rotating black hole}, Ann. Phys. \textbf{118}, 139 (1979).
\bibitem{DetweilerMass} S. L. Detweiler, \href{https://doi.org/10.1103/PhysRevD.22.2323}{Klein-Gordon equation and rotating black holes}, Phys. Rev. D \textbf{22}, 2323 (1980).
\bibitem{Dolan} S. R. Dolan, \href{https://doi.org/10.1103/PhysRevD.76.084001}{Instability of the massive Klein-Gordon field on the Kerr spacetime}, Phys. Rev. D \textbf{76}, 084001 (2007).
\bibitem{Furuhashi} H. Furuhashi and Y. Nambu, \href{https://doi.org/10.1143/PTP.112.983}{Instability of massive scalar fields in Kerr-Newman space-time}, Prog. Theor. Phys. \textbf{112}, 983 (2004).
\bibitem{Witek} H. Witek, V. Cardoso, A. Ishibashi, and U. Sperhake, \href{https://doi.org/10.1103/PhysRevD.87.043513}{Superradiant instabilities in astrophysical systems}, Phys. Rev. D \textbf{87}, 043513 (2013).
\bibitem{DolanTime} S. R. Dolan, \href{https://doi.org/10.1103/PhysRevD.87.124026}{Superradiant instabilities of rotating black holes in the time domain}, Phys. Rev. D \textbf{87}, 124026 (2013).
\bibitem{Shlapentokh} Y. Shlapentokh-Rothman, \href{https://doi.org/10.1007/s00220-014-2033-x}{Exponentially growing finite energy solutions for the Klein-Gordon equation on sub-extremal Kerr spacetimes}, Commun. Math. Phys. \textbf{329}, 859 (2014).
\bibitem{Britoreview} R. Brito, V. Cardoso, and P. Pani, \href{https://doi.org/10.1007/978-3-030-46622-0}{Superradiance}, Lect. Notes Phys. \textbf{971}, 1 (2020).
\bibitem{RosaDolan} J. G. Rosa and S. R. Dolan, \href{https://doi.org/10.1103/PhysRevD.85.044043}{Massive vector fields on the Schwarzschild spacetime: quasi-normal modes and bound states}, Phys. Rev. D \textbf{85}, 044043 (2012).
\bibitem{ProcaQNM} J. Percival and S. R. Dolan, \href{https://doi.org/10.1103/PhysRevD.102.104055}{Quasinormal modes of massive vector fields on the Kerr spacetime}, Phys. Rev. D \textbf{102}, 104055 (2020).
\bibitem{Price} R. H. Price, \href{https://doi.org/10.1103/PhysRevD.5.2419}{Nonspherical perturbations of relativistic gravitational collapse. 1. Scalar and gravitational perturbations}, Phys. Rev. D \textbf{5}, 2419 (1972).
\bibitem{LeaverGreen} E. W. Leaver, \href{https://doi.org/10.1103/PhysRevD.34.384}{Spectral decomposition of the perturbation response of the Schwarzschild geometry}, Phys. Rev. D \textbf{34}, 384 (1986).
\bibitem{HodPiran} S. Hod and T. Piran, \href{https://doi.org/10.1103/PhysRevD.58.044018}{Late time tails in gravitational collapse of a selfinteracting (massive) scalar field and decay of a selfinteracting scalar hair}, Phys. Rev. D \textbf{58}, 044018 (1998).
\bibitem{Koyama} H. Koyama and A. Tomimatsu, \href{https://doi.org/10.1103/PhysRevD.64.044014}{Asymptotic tails of massive scalar fields in Schwarzschild background}, Phys. Rev. D \textbf{64}, 044014 (2001).
\bibitem{BurkoKhanna} L. M. Burko and G. Khanna, \href{https://doi.org/10.1103/PhysRevD.70.044018}{Universality of massive scalar field late time tails in black hole space-times}, Phys. Rev. D \textbf{70}, 044018 (2004).
\bibitem{GuttelTisseur} S. G\"{u}ttel and F. Tisseur, \href{https://doi.org/10.1017/s0962492917000034}{The nonlinear eigenvalue problem}, Acta Numerica \textbf{26}, 1 (2017).
\bibitem{EPHeiss} W.D. Heiss, \href{https://doi.org/10.1088/1751-8113/45/44/444016}{The physics of exceptional points}, J. Phys. A \textbf{45}, 444016 (2012).
\bibitem{Dembowski} C. Dembowski, \textit{et al.}, \href{https://doi.org/10.1103/physrevlett.86.787}{Experimental Observation of the Topological Structure of Exceptional Points}, Phys. Rev. Lett. \textbf{86}, 787 (2001).
\bibitem{HeissHarney} W.D. Heiss and H.L. Harney, \href{https://doi.org/10.1007/s100530170017}{The Chirality of Exceptional Points}, Eur. Phys. J. D \textbf{17}, 149 (2001).
\bibitem{Rotter} I. Rotter, \href{https://doi.org/10.1088/1751-8113/42/15/153001}{A non-Hermitian Hamilton operator and the physics of open quantum systems}, J. Phys. A \textbf{42}, 153001 (2009).
\bibitem{Miri} M.-A. Miri and A. Al\`{u}, \href{https://doi.org/10.1126/science.aar7709}{Exceptional points in optics and photonics}, Science \textbf{363}, aar7709 (2019).
\bibitem{BerryUzdin} M. V. Berry and R. Uzdin, \href{https://doi.org/10.1088/1751-8113/44/43/435303}{Slow non-Hermitian cycling: exact solutions and the Stokes phenomenon}, J. Phys. A: Math. Theor. \textbf{44}, 435303 (2011).
\bibitem{Doppler} J. Doppler, \textit{et al.}, \href{https://doi.org/10.1038/nature18605}{Dynamically encircling an exceptional point for asymmetric mode switching}, Nature \textbf{537}, 76 (2016).
\bibitem{XuEP} H. Xu, D. Mason, L. Jiang, and J.G. E. Harris, \href{https://doi.org/10.1038/nature18604}{Topological energy transfer in an optomechanical system with exceptional points}, Nature \textbf{537}, 80 (2016).
\bibitem{YangGeo} H. Yang, D. A. Nichols, F. Zhang, A. Zimmerman, Z. Zhang, and Y. Chen, \href{https://doi.org/10.1103/PhysRevD.86.104006}{Quasinormal-mode spectrum of Kerr black holes and its geometric interpretation}, Phys. Rev. D \textbf{86}, 104006 (2012).
\bibitem{Nollert96} H.-P. Nollert, \href{https://doi.org/10.1103/PhysRevD.53.4397}{About the significance of quasinormal modes of black holes}, Phys. Rev. D \textbf{53}, 4397 (1996).
\bibitem{SpectralInstability} J. L. Jaramillo, R. Panosso Macedo, and L. Al Sheikh, \href{https://doi.org/10.1103/PhysRevX.11.031003}{Pseudospectrum and Black Hole Quasinormal Mode Instability}, Phys. Rev. X \textbf{11}, 031003 (2021).
\bibitem{DestounisPS} K. Destounis, R. P. Macedo, E. Berti, V. Cardoso, and J. L. Jaramillo, \href{https://doi.org/10.1103/PhysRevD.104.084091}{Pseudospectrum of Reissner-Nordstr\"{o}m black holes: Quasinormal mode instability and universality}, Phys. Rev. D \textbf{104}, 084091 (2021).
\bibitem{SarkarPS} S. Sarkar, M. Rahman, and S. Chakraborty, \href{https://doi.org/10.1103/PhysRevD.108.104002}{Perturbing the perturbed: Stability of quasinormal modes in presence of a positive cosmological constant}, Phys. Rev. D \textbf{108}, 104002 (2023).
\bibitem{NollertPrice} H.-P. Nollert and R. H. Price, \href{https://doi.org/10.1063/1.532698}{Quantifying excitations of quasinormal mode systems}, J. Math. Phys. \textbf{40}, 980 (1999).
\bibitem{flea} M. H.-Y. Cheung, K. Destounis, R. P. Macedo, E. Berti, and V. Cardoso, \href{https://doi.org/10.1103/PhysRevLett.128.111103}{Destabilizing the Fundamental Mode of Black Holes: The Elephant and the Flea}, Phys. Rev. Lett. \textbf{128}, 111103 (2022).
\bibitem{stable} E. Berti, \textit{et al.}, \href{https://doi.org/10.1103/PhysRevD.106.084011}{Stability of the fundamental quasinormal mode in time-domain observations against small perturbations}, Phys. Rev. D \textbf{106}, 084011 (2022).
\bibitem{BertiExcite} E. Berti and V. Cardoso, \href{https://doi.org/10.1103/PhysRevD.74.104020}{Quasinormal ringing of Kerr black holes. I. The Excitation factors}, Phys. Rev. D \textbf{74}, 104020 (2006).
\bibitem{moto} H. Motohashi, \href{https://doi.org/10.1103/PhysRevLett.134.141401}{Resonant Excitation of Quasinormal Modes of Black Holes}, Phys. Rev. Lett. \textbf{134}, 141401 (2025).
\bibitem{chords} N. Oshita, E. Berti, and V. Cardoso, \href{https://doi.org/10.1103/ht2n-vvvh}{Unstable Chords and Destructive Resonant Excitation of Black Hole Quasinormal Modes}, Phys. Rev. Lett. \textbf{135}, 031401 (2025).
\bibitem{ring} R. Panosso Macedo, T. Katagiri, K.-i. Kubota, and H. Motohashi, \href{https://doi.org/10.1103/5w5d-kr25}{Exceptional points and resonance in black hole ringdown}, Phys. Rev. D \textbf{113}, L121504 (2026).
\bibitem{Teuk} S. A. Teukolsky, \href{https://doi.org/10.1086/152444}{Perturbations of a rotating black hole. 1. Fundamental equations for gravitational electromagnetic and neutrino field perturbations}, Astrophys. J. \textbf{185}, 635 (1973).
\bibitem{TeukPress} S.A. Teukolsky and W.H. Press, \href{https://doi.org/10.1086/153180}{Perturbations of a rotating black hole. III - Interaction of the hole with gravitational and electromagnetic radiation}, Astrophys. J. \textbf{193}, 443 (1974).
\bibitem{Leaver} E.W. Leaver, \href{https://doi.org/10.1098/rspa.1985.0119}{An Analytic representation for the quasi normal modes of Kerr black holes}, Proc. R. Soc. A \textbf{402}, 285 (1985).
\bibitem{PaniReview} P. Pani, \href{https://doi.org/10.1142/S0217751X13400186}{Advanced Methods in Black-Hole Perturbation Theory}, Int. J. Mod. Phys. A \textbf{28}, 1340018 (2013).
\bibitem{Isomono} B. Carneiro da Cunha and F. Novaes, \href{https://doi.org/10.1007/JHEP11(2015)144}{Kerr Scattering Coefficients via Isomonodromy}, J. High Energy Phys. \textbf{11}, 144 (2015).
\bibitem{RiemannHilbert} B. Carneiro da Cunha and J. P. Cavalcante, \href{https://doi.org/10.1103/PhysRevD.102.105013}{Confluent conformal blocks and the Teukolsky master equation}, Phys. Rev. D \textbf{102}, 105013 (2020).
\bibitem{IsomonoQNMs} B. C. da Cunha and J. P. Cavalcante, \href{https://doi.org/10.1103/PhysRevD.104.084051}{Teukolsky master equation and Painlev\'{e} transcendents: Numerics and extremal limit}, Phys. Rev. D \textbf{104}, 084051 (2021).
\bibitem{Jansen} A. Jansen, \href{https://doi.org/10.1140/epjp/i2017-11825-9}{Overdamped modes in Schwarzschild-de Sitter and a Mathematica package for the numerical computation of quasinormal modes}, Eur. Phys. J. Plus \textbf{132}, 546 (2017).
\bibitem{LinQian} K. Lin and W.-L. Qian, \href{https://doi.org/10.1088/1361-6382/aa6643}{A Matrix Method for Quasinormal Modes: Schwarzschild Black Holes in Asymptotically Flat and (Anti-) de Sitter Spacetimes}, Class. Quantum Grav. \textbf{34}, 095004 (2017).
\bibitem{AnsorgMacedo} M. Ansorg and R. Panosso Macedo, \href{https://doi.org/10.1103/PhysRevD.93.124016}{Spectral decomposition of black-hole perturbations on hyperboloidal slices}, Phys. Rev. D \textbf{93}, 124016 (2016).
\bibitem{KerrHyper} R. Panosso Macedo, \href{https://doi.org/10.1088/1361-6382/ab6e3e}{Hyperboloidal framework for the Kerr spacetime}, Class. Quantum Grav. \textbf{37}, 065019 (2020).
\bibitem{Ripley} J. L. Ripley, \href{https://doi.org/10.1088/1361-6382/ac776d}{Computing the quasinormal modes and eigenfunctions for the Teukolsky equation using horizon penetrating, hyperboloidally compactified coordinates}, Class. Quantum Grav. \textbf{39}, 145009 (2022).
\bibitem{Spheroidal} E. Berti, V. Cardoso, and M. Casals, \href{https://doi.org/10.1103/PhysRevD.73.024013}{Eigenvalues and eigenfunctions of spin-weighted spheroidal harmonics in four and higher dimensions}, Phys. Rev. D \textbf{73}, 024013 (2006).
\bibitem{CookZ} G. B. Cook and M. Zalutskiy, \href{https://doi.org/10.1103/PhysRevD.90.124021}{Gravitational perturbations of the Kerr geometry: High-accuracy study}, Phys. Rev. D \textbf{90}, 124021 (2014).
\bibitem{BertiCode} L. C. Stein, \href{https://doi.org/10.21105/joss.01683}{qnm: A Python package for calculating Kerr quasinormal modes, separation constants, and spherical-spheroidal mixing coefficients}, J. Open Source Softw. \textbf{4}, 1683 (2019).
\bibitem{Beyn} W.-J. Beyn, \href{https://doi.org/10.1016/j.laa.2011.03.030}{An integral method for solving nonlinear eigenvalue problems}, Linear Algebra and its Applications \textbf{436}, 3839 (2012).
\bibitem{Zhao:2026nce}
J.~K.~Zhao and T.~Zi,
[arXiv:2611.05201 [gr-qc]].

\end{thebibliography}
\end{document}